\documentclass[11pt]{article}
\usepackage{amssymb}
\usepackage{amsfonts}
\usepackage{mathbbold}
\usepackage{amssymb,latexsym}
\usepackage{amsmath}
\usepackage{graphicx}
\usepackage{xcolor}
\usepackage{placeins}
\usepackage{amsmath,amsfonts,amssymb,amsbsy,amsthm,latexsym,lscape}
\usepackage{url}
\usepackage{array}

\def\oneandahalf{\par\baselineskip=18pt}

\def\E{{\rm E}}
	{\end{list}}
\newenvironment{hangref}{\begin{list}{}{\setlength{\itemsep}{0pt}%
			\setlength{\parsep}{0pt}\setlength{\leftmargin}{+\parindent}%
			\setlength{\itemindent}{-\parindent}}}{\end{list}}

\def\standard{\oddsidemargin=0in
	\evensidemargin=0in
	\topmargin =-.5in
	\textheight=9.0in
	\textwidth=6.5in}

\standard

\newtheorem{theorem}{Theorem}%
\newtheorem{proposition}{Proposition}%
\newtheorem{lemma}{Lemma}%

\begin{document}

\normalsize

\title{
Portfolio Risk Measurement and Optimization Based on Gaussian Mixture Models}

\author{
        Zhaolin Hu\\
        {\footnotesize
        School of Economics and
        Management, Tongji University, Shanghai 200092, China}\\
                \\
        Jing Li \\
          {\footnotesize
        School of Economics and
        Management, Tongji University, Shanghai 200092, China}\\
                        \\
        Shushang Zhu \\
          {\footnotesize
        School of Business, Sun Yat-Sen University, Guangzhou 510275, China}\\
        \\
        Wenchu Zhang\thanks{Corresponding author} \\
          {\footnotesize
        School of Economics and
        Management, Tongji University, Shanghai 200092, China}
}

\date{}
\maketitle

\begin{abstract}
In this paper, we propose a joint input modeling and computation approach in risk measurement and portfolio optimization. We propose to use the Gaussian mixture model (GMM) to learn the randomness of the asset returns. We show that under GMM, the moments, the conditional value-at-risk (CVaR) and the entropic risk measure (ERM) have analytical structures. Based on the structures, we study how to reduce the stochastic problems to deterministic ones for risk measurement and portfolio optimization. We build interesting connection between using Gaussian kernel density as input distribution and imposing $l_2$ regularization in portfolio optimization models. We also relate the results to the well known CVaR approximation and Bernstein approximation of chance constrained programs. We test our approach via a number of numerical experiments.
\end{abstract}

\oneandahalf

\section{Introduction}\label{sec:intro}

Financial system is a substantial component of the modern economic and social system. Maintaining the stability of the financial system is of great importance to individuals, agents, and nations. A healthy and stable financial system is inseparable from effective risk measurement and management. Since the 1950s, financial risk management has entered a new era of quantification. Various risk measures, such as variance, semi-variance, lower partial moment, value-at-risk (VaR), conditional value at risk (CVaR), and coherent/convex risk measures, have been proposed and studied. Among these measures, the VaR has been used most widely and has played an important role in the financial industry. Nevertheless, it is far from perfection and its limitations are concerned by the decision makers. Both academia and industry have experienced long exploration on what kinds of risk measures are appropriate for specific risk management purpose. Artzner et al. (1999) introduced a framework that uses an axiom system to define the risk measure. They proposed the notion of coherent risk measures, of which CVaR is an important instance. CVaR has received considerable   attention in recent years, due to its ability to model certain risk aspects and its desirable mathematical properties. Based on the axiom framework, a slightly relaxed notion called convex risk measure was also proposed shortly (e.g., F\"{o}llmer and Schied (2002)). The entropic risk measure (ERM) is a representative measure of this class.

Financial risk management practice often requires assessing the potential risks and optimizing the concerned performance measures. In this paper, we consider risk measurement and portfolio optimization with several risk measures. To conduct risk measurement and portfolio optimization, two procedures are directly involved. First, we need to specify the distribution of the random parameters. Second, we need to provide methods to efficiently assess/optimize the performance measures. The analytical expressions of risk measures, e.g., VaR, CVaR or ERM are often not available for a general distribution except for some special cases, e.g., for a Gaussian (normal) distribution. Due to its simplicity, the Gaussian distribution is widely used in the financial practice. However, the empirical studies often show that the actual distribution of the loss rate of financial assets admits some characteristics that a Gaussian distribution cannot model, e.g., high kurtosis, heavy tail, asymmetry, or multimodality. In such cases, the use of Gaussian distribution is of concern and alternative models are then used. For example, Huisman et al. (1998) used the Student's $t$ distribution to fit the left-tail distributions of the US stock index yields and bond index yields, and then calculated the corresponding VaR values and compared them with the results under the assumption of Gaussian distribution.  %
Danielsson et al. (2000) and Brooks et al. (2005) used extreme value theory to fit the tail distribution of stock portfolio and futures contract yields and calculate their VaR value. Nadarajah et al. (2017) summarized the parameter distributions that can be used to fit financial asset returns, and provided formulas for calculating VaR and CVaR under different distribution assumptions. %

In contrast to the parametric approach, the nonparametric approach does not introduce a distribution family. The kernel method is a typical nonparametric approach, which uses the sample points together with a so called kernel function to construct the density. The kernel method is widely used in financial risk management. Yao et al. (2013) studied a nonparametric estimation based mean-CVaR portfolio selection model. The authors also conducted a comprehensive review for the nonparametric approach. Cui et al. (2018) considered a kernel-based mean-VaR problem and developed efficient procedures to solve the problem.

In this paper, we study a semiparametric approach. More specifically, we propose to use a Gaussian mixture model (GMM) to learn the financial data. GMM has been used widely in statistics and machine learning to model the randomness. McLachlan and Peel (2000) and Bishop (2006) studied comprehensively the properties of GMM. GMM can be interpreted from a hidden variable perspective. In finance, we can think that the market is affected by some random factors and admits different regimes, e.g., bull and bear. The application of GMM has a deep root in financial risk measurement. At the early stage of developing VaR measurement, GMM was already considered as a tool to model the random distribution of the risk factor, see, e.g., Zangari (1996), Venkataraman (1997) and Duffie and Pan (1997). Buckley et al. (2008) studied portfolio optimization with GMM. They focused on the GMM with two components and showed characterization of efficient portfolio for some objective functions. They reviewed the rich literature that discussed the use of GMM in finance. Hu et al. (2022) studied using GMM to model the randomness in a chance constrained program (CCP) and discussed how to solve several classes of CCPs under GMM. In this paper, we conduct input modeling for risk measurement and optimization using GMM. It is worthwhile noting that there are alternative mixing modes for GMM. Wang and Taaffe (2015) proposed a GMM approach for conducting the distribution input modeling. They first used a one dimensional GMM to fit each marginal distribution, and then set the covariance matrix of an input random vector to match the covariance matrix of the output random vector. The approach of Wang and Taaffe (2015) is not an exact distribution fitting approach. Instead, it is a data generating method, and is an alternative approach to the famous Normal to Anything (NORTA) procedure (Cario and Nelson 1997).

When a closed form for a risk measure is not available, numerical procedures may need to be implemented. Simulation is then widely used in financial risk management (see, e.g., Glasserman (2004), Hong and Liu (2009)). Hong et al. (2014) conducted a review on various simulation methods for VaR and CVaR. In this paper, we consider the widely used risk measures including moments, CVaR and ERM. We show that under the GMM, the risk measures can be computed analytically. Based on the expressions, we study the corresponding portfolio optimization problems under GMM. For the mean-variance model, we show that when the distribution of the asset losses is modeled as a Gaussian kernel density, which is a special instance of GMM, the optimization problem can be expressed as a regularized sample mean-variance model. The square of the bandwidth of the Gaussian kernel density is equal to the regularization parameter. This establishes an interesting connection between the Gaussian kernel density estimation and the ridge-type $l_2$ regularization in portfolio optimization. The resulting regularization has a structure analogous to the penalty used in ridge regression and may improve the solution stability. Regularization has been widely studied and adopted in portfolio optimization models. For instance, Brodie et al. (2009) imposed the $l_1$ norm penalty in the mean-variance model and showed that their model could promote sparsity and achieve solution with more promising performance than the evenly
weighted portfolio in the empirical study. Our finding can help further interpret the regularization and kernel density modeling.

For the CVaR and ERM optimization, we show that the problems can be converted to deterministic optimization problems so that deterministic computation techniques can be implemented. Therefore, we do not need to use simulation methods. This may be convenient to financial practice. For the ERM optimization, we show that when using the Gaussian kernel density, the problem can also transformed as a regularized sample problem, indicating similar stable and robust effects as in the mean-variance framework. For the CVaR optimization, although we do not have an explicit regularization term in the analytical reformulation, our numerical experiments still shows such regularization effects. We also consider the CVaR and Bernstein approximations of CCPs and derive deterministic equivalences of these approximations under GMM.

The rest of this paper is organized as follows. In Section \ref{sec:GMM} we introduce GMM and discuss its properties. In Sections \ref{sec:MV} to \ref{sec:ERM}, we consider the moments, CVaR and ERM, and the corresponding portfolio optimization problems respectively. We relate the results to convex approximations of CCPs in Section \ref{sec:CACCP}. We conduct some numerical study in Section \ref{sec:num}.
Section \ref{sec:con} concludes the paper. %

\section{Gaussian Mixture Models}\label{sec:GMM}

In this section, we first discuss the notion and properties of the GMM. We first introduce a univariate GMM and then consider multivariate generalizations for the GMM. The density function of a univariate GMM is as follows
\begin{equation}\label{equ:mixGauss}
p(z)=\sum_{j=1}^K \pi_j \mathcal{N}(\left.z\right|\mu_j,\sigma_j^2),
\end{equation}
where each component $\mathcal {N}(\left.z\right|\mu_j,\sigma_j^2)$ is
a Gaussian density function with mean $\mu_j$ and variance $\sigma_j^2$, $K$ is the number of components, and $\pi_j>0$ is the weight of the $j$-th component, satisfying $\sum_j^K \pi_j=1$. Throughout the paper, we assume that $\sigma_j^2>0, j=1,\cdots, K$.

When a single random loss position is extended to a portfolio of positions, one needs to consider a joint distribution for the positions. Suppose an investor aims to invest on $d$
assets with random returns. Let $\xi=(\xi_1,\cdots,\xi_d)^{\rm T}$ where
$\xi_i$ is the loss of asset $i$. Suppose $x_i$ is the capital
invested in asset $i$. Then the total loss position of the portfolio is
$H(x,\xi)=x^{\rm T}\xi$ where $x=(x_1,\cdots,x_d)^{\rm T}$. We propose to use a multivariate GMM to model the distribution of $\xi$. There are alternative ways to generalize the notion of univariate GMM to the multivariate counterpart. The most natural extension is to directly use a multivariate Gaussian distribution. This is often adopted in statistics and machine learning, see, e.g., McLachlan and Peel (2000) and Bishop (2006). In this framework, the density function of the multivariate GMM takes the following form
\begin{equation}\label{equ:mixMGauss}
p(z)=\sum_{j=1}^K \pi_j \mathcal
{N}(\left.z\right|\mu_j,\Sigma_j),
\end{equation}
where each component $\mathcal {N}(\left.z\right|\mu_j,\Sigma_j)$ is
a multivariate Gaussian density function with mean vector $\mu_j$
and covariance matrix $\Sigma_j$. Similarly, we assume throughout that $\Sigma_j, j=1,\cdots, K$ are positive definite.

An important property of GMM is its linearity in expectation. Specifically, let $\xi$ denote a random vector with density (\ref{equ:mixMGauss}). Let $p_j$ denote the component density $\mathcal {N}(\left.z\right|\mu_j,\Sigma_j)$. Suppose that $H(\xi)$ is a function of $\xi$ and that $\E_{p_j}\left[H(\xi)\right]$ is finite valued for all $j=1,\cdots, K$. Then
\begin{equation}\label{equ:linearity}
\E_{p}\left[H(\xi)\right]= \sum_{j=1}^K \pi_j\E_{p_j}\left[H(\xi)\right].
\end{equation}
Equation (\ref{equ:linearity}) indicates that the expectation under a GMM is equal to a weighted sum of expectations under the component distributions. It will be used in the analysis below. Another important property of GMM is the linear closure, as indicated in the following proposition.
\begin{proposition}\label{pro:GMMLinear}
Suppose that $\xi$ follows a $d$-dimensional GMM with density (\ref{equ:mixMGauss}). For a $k\times d$ matrix $A$, suppose that $A\Sigma_jA^{\rm T}, j=1,\cdots,K$ are positive definite. Then $\eta=A \xi$ follows a $k$-dimensional GMM with the following density
\begin{equation*}
p_{\eta}(z)=\sum_{j=1}^K \pi_j \mathcal
{N}(\left.z\right|A\mu_j,A\Sigma_jA^{\rm T}).
\end{equation*}
\end{proposition}
\noindent\textbf{Proof.} We verify the density function of $\eta$. By the linearity,
\begin{equation*}
{\Pr}\left\{\eta\le z\right\}={\Pr}\left\{A \xi\le z\right\}=\E_p\left[\mathbbold{1}_{\{A \xi\le z\}}\right]=\sum_{j=1}^K \pi_j \E_{p_j}\left[\mathbbold{1}_{\{A \xi\le z\}}\right].
\end{equation*}
Note that $A\Sigma_jA^{\rm T}, j=1,\cdots, K$ are positive definite. From the property of multivariate Gaussian distribution, when $\xi$ follows $\mathcal
{N}(\left.z\right|\mu_j,\Sigma_j)$, $A \xi$ follows a multivariate Gaussian distribution $\mathcal
{N}(\left.z\right|A\mu_j,A\Sigma_jA^{\rm T})$ whose covariance matrix is positive definite. It follows that $\eta$ has the density function
\begin{equation*}
p(z)=\frac{\partial{\Pr}\left\{\eta\le z\right\}}{\partial z}=\sum_{j=1}^K \pi_j \frac{\partial\E_{p_j}\left[\mathbbold{1}_{\{A \xi\le z\}}\right]}{\partial z} =\sum_{j=1}^K \pi_j \mathcal
{N}(\left.z\right|A\mu_j,A\Sigma_jA^{\rm T}).
\end{equation*}
where $\frac{\partial}{\partial z}$ denotes the multiple derivative with respect to all the elements of $z$.
This concludes the proof. \hfill$\Box$

Proposition \ref{pro:GMMLinear} shows that the linear transformation of a GMM is still a GMM. It implies that the marginal distribution of a multivariate GMM is a univariate GMM. To see this, set $A=e_i^{\rm T}$ where $e_i$ is a column vector whose $i$-th element is 1 and other elements are $0$. Then the $i$-th element $\xi_i$ of $\xi$ equals $A\xi$ and follows a GMM with density
$p_{\xi_i}(z)=\sum_{j=1}^K \pi_j \mathcal
{N}(\left.z\right|\mu_{ji}, \Sigma_{ji})$ where $\mu_{ji}$ is the $i$-th element of $\mu_j$ and $\Sigma_{ji}$ is the $i$-th principal diagonal element of $\Sigma_j$.
From the property we also see that $H(x,\xi)=x^{\rm T}\xi$ follows a univariate GMM for any $x\not=0$. This can be used to analyze the portfolio position.

To implement the GMM in financial risk management, we need to learn the GMM from the financial data. A conventional approach to learn the GMM is to use the expectation maximization procedure, see, e.g., Bishop (2006). Alternative approaches have also been developed and used in the literature. For instance, Bandi et al. (2019) used a mixed integer optimization approach to learn the GMM. In this paper, we follow the detailed procedures in Hu et al. (2022).

\subsection{Gaussian Kernel Density}

The GMM includes the Gaussian kernel density as a special instance. Note that the kernel density estimation is a widely used nonparametric density estimation approach. To see this, we consider a Gaussian kernel density that is constructed from the data. Suppose that we have a set of independent and identically distributed (i.i.d.) sample of $\xi$, denoted as $\left\{\xi^{(1)},\cdots,\xi^{(n)}\right\}$. Suppose that ${\cal K}$ is a $d$-dimensional Gaussian kernel function, that is, ${\cal K}(z)=\left(2\pi\right)^{-d/2}\exp\left\{-\frac{1}{2}z^{\rm T}z\right\}$, which is the density function of a standard multivariate Gaussian distribution.
The kernel density is then
\begin{equation}\label{eqn:kernel}
\hat p(z)=\frac{1}{nh^d}\sum_{j=1}^n {\cal K}\left(\frac{z-\xi^{(j)}}{h}\right),
\end{equation}
where $h$ is the bandwidth parameter. The bandwidth $h$ is important to the kernel density estimation. There has been an extensive study on specifying $h$. Note that
\begin{equation}\label{eqn:kernelG}
\frac{1}{nh^d}\sum_{j=1}^n {\cal K}\left(\frac{z-\xi^{(j)}}{h}\right)=\frac{1}{n}\sum_{j=1}^n \frac{1}{\left(2\pi\right)^{d/2}h^d}\exp\left\{-\frac{\left(z-\xi^{(j)}\right)^{\rm T}\left(z-\xi^{(j)}\right)}{2h^2}\right\}.
\end{equation}
Therefore, the density (\ref{eqn:kernel}) is a GMM with $n$ equally weighted components and each component is $\mathcal {N}(\left.z\right|\xi^{(j)},h^2 I_d)$, where $I_d$ is the identity matrix.

\section{Moments and Mean-Variance Framework}\label{sec:MV}

We have introduced the GMM and discussed its properties. In the following sections, we study risk measurement and portfolio optimization under GMM. We focus on three risk measures, the moments,  the CVaR, and the ERM, which are widely used in financial risk management.

\subsection{Moments}

We first consider the moments. We derive a unified formula for the moments of GMM. Based on the Stein lemma and the linearity of GMM, we establish the following proposition.
\begin{proposition}\label{pro:GMMmoment}
Suppose that $\eta$ follows the GMM with density (\ref{equ:mixGauss}). Then for any integer $m\ge 1$,
\begin{equation}\label{equ:moment}
\E\left[\eta^m\right]=\sum_{j=1}^K \pi_j\left[ \sum_{i=0}^m C_m^i a_{ij} \mu_j^{m-i}\right],
\end{equation}
where $C_m^i=\frac{m!}{i!(m-i)!}$ and
\begin{equation*}
a_{ij}=\left\{\begin{array}{cc} 1, & \mbox{for}\ i=0 \\[6pt] 0, & \mbox{for odd}\ i>0 \\[6pt]  \left(\sigma_j^2\right)^{i/2}(i-1)(i-3)\cdots 1, &
\mbox{for even}\ i>0
\end{array}\right. ,
\end{equation*}
and for any integer $n\ge 1$,
\begin{equation}\label{equ:cmoment}
\E\left[\left(\eta-\E\left[\eta\right]\right)^n\right]=\sum_{k=0}^n C_n^k\E\left[\eta^k\right] \left(-\E\left[\eta\right]\right)^{n-k}.
\end{equation}
\end{proposition}

\noindent\textbf{Proof.} Consider a random variable $\zeta_j$ following a Gaussian distribution $\mathcal
{N}(\left.z\right|\mu_j,\sigma_j^2)$. By using Stein lemma one can show that
\begin{equation*}
\E\left[\left(\zeta_j-\mu_j\right)^i\right]=\left\{\begin{array}{cc} 1, & \mbox{for}\ i=0 \\[6pt] 0, & \mbox{for odd}\ i>0 \\[6pt]  \left(\sigma_j^2\right)^{i/2}(i-1)(i-3)\cdots 1, &
\mbox{for even}\ i>0
\end{array}\right. =a_{ij}.
\end{equation*}
Then by the binomial expansion,
\begin{equation*}
\E\left[\zeta_j^m\right]=\E\left[ \sum_{i=0}^m C_m^i\left(\zeta_j-\mu_j\right)^i\mu_j^{m-i}\right]=\sum_{i=0}^m C_m^i a_{ij} \mu_j^{m-i}.
\end{equation*}
Then by the linearity of GMM,
\begin{equation*}
\E\left[\eta^m\right]=\sum_{j=1}^K \pi_j\E_{p_j}\left[\zeta_j^m\right]=\sum_{j=1}^K \pi_j\left[ \sum_{i=0}^m C_m^i a_{ij} \mu_j^{m-i}\right].
\end{equation*}
Finally, by the binomial expansion, we obtain (\ref{equ:cmoment}).
This concludes the proof. \hfill$\Box$

\subsection{Mean-Variance Model}

Now we consider Markowitz's mean-variance model (Markowitz 1952) under the kernel density. Throughout the portfolio optimization models in this paper, we use the long-only, fully invested feasible set
\begin{equation*}
X:=\left\{x\in\mathbb{R}^d:{\bf 1}^{\rm T}x=1,~x\geq 0\right\},
\end{equation*}
where ${\bf 1}$ denotes the $d$-dimensional vector of ones. Given the portfolio of $d$ assets with a loss vector $\xi$ and a $d$-dimensional decision vector $x$, the mean-variance model takes the following form
\begin{eqnarray}\label{vprogram}
&\displaystyle\mathop{\mbox{minimize}}_{x\in X} & \mbox{V}\left(\xi^{\rm T} x\right)\\
&\mbox{ subject to} & \E\left[\xi^{\rm T} x\right]\le r, \nonumber
\end{eqnarray}
where the expectation $\E$ and the variance $\mbox{V}$ are taken with respect to the true input distribution of $\xi$. However, in practice, the true distribution is unknown. Thus the decision maker needs to specify an input distribution based on the data/information available.  
Suppose that we have a set of i.i.d. sample $\left\{\xi^{(1)},\cdots,\xi^{(n)}\right\}$. A conventional approach for the mean-variance model is to use the empirical distribution of $\xi$ as the input distribution. We use the sample to estimate the mean vector and covariance matrix of $\xi$. Let $\hat\mu=\frac{1}{n} \sum_{j=1}^n\xi^{(j)}$ and $\hat\Sigma=\frac{1}{n}\sum_{j=1}^n \left(\xi^{(j)}-\hat\mu\right) \left(\xi^{(j)}-\hat\mu\right)^{\rm T}$. When the empirical distribution is used, Problem (\ref{vprogram}) can be reformulated as (see, e.g., Hu (2025))
\begin{eqnarray}\label{vprogramSAA}
&\displaystyle\mathop{\mbox{minimize}}_{x\in X} & x^{\rm T}\hat\Sigma x\\
&\mbox{ subject to} & \hat\mu^{\rm T} x\le r. \nonumber
\end{eqnarray}
Now we use the kernel density (\ref{eqn:kernel}) as the input distribution for Problem (\ref{vprogram}). We present the following theorem.
\begin{theorem}\label{thm:mvregu}
Suppose that $\xi$ follows density (\ref{eqn:kernel}). Then Problem (\ref{vprogram}) is equivalent to the following problem
\begin{eqnarray}\label{vprogramkernel}
&\displaystyle\mathop{\mbox{minimize}}_{x\in X} & x^{\rm T}\hat\Sigma x+h^2x^{\rm T}x\\
&\mbox{ subject to} & \hat\mu^{\rm T} x\le r. \nonumber
\end{eqnarray}

\end{theorem}
\noindent\textbf{Proof.} Suppose that $\xi$ follows density (\ref{eqn:kernel}), i.e., $\hat p$. Note that from Proposition \ref{pro:GMMLinear}, $\xi^{\rm T} x$ follows a univariate GMM $\sum_{j=1}^n \frac{1}{n} \mathcal{N}(\left.z\right|{\xi^{(j)}}^{\rm T} x,h^2x^{\rm T}x)$. To facilitate the deduction, we write $\E$ and $\mbox{V}$ explicitly as $\E_{\hat p}$ and $\mbox{V}_{\hat p}$. The expectation $\E_{\hat p}\left(\xi^{\rm T} x\right)=\hat\mu^{\rm T} x$. By Proposition \ref{pro:GMMmoment}, the variance
\begin{eqnarray*}
\mbox{V}_{\hat p}\left(\xi^{\rm T} x\right)&=&\E_{\hat p}\left[\left(\xi^{\rm T} x\right)^2\right]-\left[\E_{\hat p}\left(\xi^{\rm T} x\right)\right]^2\\
&=& \sum_{j=1}^n\frac{1}{n}\left[\left({\xi^{(j)}}^{\rm T} x\right)^2+h^2\left(x^{\rm T}x\right)\right]-\left[\frac{1}{n}\sum_{j=1}^n {\xi^{(j)}}^{\rm T} x \right]^2  \\
&=& x^{\rm T}\left(\frac{1}{n}\sum_{j=1}^n \xi^{(j)}{\xi^{(j)}}^{\rm T}-\hat\mu\hat\mu^{\rm T}  \right) x+h^2x^{\rm T}x.  \\
&=& x^{\rm T}\hat\Sigma x+h^2x^{\rm T}x.
\end{eqnarray*}
This shows the equivalence. \hfill$\Box$

Problem (\ref{vprogramkernel}) differs from Problem (\ref{vprogramSAA}) by a quadratic term of $x$, which can be viewed as a regularization term. This formulation shows an interesting equivalence between using the Gaussian kernel density to model the randomness and imposing regularization in the mean-variance model. The formulation has a similar structure as the regularized portfolio optimization model of Brodie et al. (2009). Brodie et al. (2009) showed that their $l_1$ regularized model can be regarded as the {\it Lasso regression}. It is well known that Lasso regression could typically achieve sparse solutions (Tibshirani 1996). Brodie et al. (2009) used the regularized model to conduct empirical studies and they found that the model could obtain sparse optimal portfolio. Similarly, because reformulation (\ref{vprogramkernel}) contains an $l_2$ penalty, it can be viewed as a ridge-type $l_2$-regularized portfolio optimization model with a structure analogous to ridge regression. In the sample based mean-variance model, i.e., Problem (\ref{vprogramSAA}), when the sample size is not large enough or there is some colinearity between assets, the sample covariance matrix $\hat\Sigma$ may tend to be singular or have large condition number. Then it may result in unstable solution to Problem (\ref{vprogramSAA}). In statistics, ridge regression is often used to overcome such instability. By adding an $l_2$ regularization term, Problem (\ref{vprogramkernel}) may achieve a more stable solution. Under the long-only, fully invested constraint, the $l_2$ penalty tends to reduce portfolio concentration and may improve the stability of the optimal weights.

In Problem (\ref{vprogramkernel}), the regularization parameter is the square of the bandwidth of the Gaussian kernel density. When the bandwidth is large, the density will be smoother but fit the data less well. The optimal portfolio will have large bias. On the other hand, when the bandwidth is small, the fitting to the data becomes more accurate. However, it may also cause overfitting and may yield less ideal out-of-sample performance. Therefore, in practice, we need to determine some appropriate bandwidth. Note that this is a common practice for kernel density. When imposing on then mean-variance model, our result shows that this is equivalent to determining some appropriate regularization parameter. In the numerical experiments, we will justify these findings empirically.

\section{Conditional Value-at-risk}\label{sec:CVaR}

The second risk measure we consider is the CVaR. Rockafellar and Uryasev (2000, 2002) showed that the CVaR for a general distribution can be unifiedly expressed as the following stochastic program:
\begin{equation}\label{CVaRdef}
\mbox{CVaR}_{1-\alpha}(\eta)=\inf_{t\in\Re}\left\{\frac{1}{\alpha}
\E\left[[\eta-t]^+\right]+t\right\}
\end{equation}
where $[z]^+=\max\left\{z,0\right\}$. They studied portfolio optimization using CVaR. They considered the sample problem of the stochastic optimization problem and transformed the problem to a linear program.
Based on the definition (\ref{CVaRdef}), we build the following result on the computation of CVaR.
\begin{theorem}\label{thm:cvarGMM}
 Suppose that $\eta$ follows a GMM with density (\ref{equ:mixGauss}). Then the function $\frac{1}{\alpha}
\E\left[[\eta-t]^+\right]+t$ in (\ref{CVaRdef}) is equal to
\begin{equation}\label{equ:cvarGMM}
\frac{1}{\alpha} \sum_{j=1}^K \pi_j \mu_j \left[1-\Phi\left(\frac{t-\mu_j}{\sigma_j}\right)\right]+ \frac{1}{\alpha}  \sum_{j=1}^K \pi_j\sigma_j \phi\left(\frac{t-\mu_j}{\sigma_j}\right)-\frac{t}{\alpha}+\frac{t}{\alpha}\sum_{j=1}^K \pi_j \Phi\left(\frac{t-\mu_j}{\sigma_j}\right)+t,
\end{equation}
where $\phi(z)$ is the density
function of the standard Gaussian distribution.
\end{theorem}

To prove Theorem \ref{thm:cvarGMM}, we need some properties of a truncated Gaussian distribution. A truncated Gaussian distribution is a distribution in which the value of a random variable that obeys the Gaussian distribution is restricted, and its density function is
\begin{eqnarray*}
f(z,\mu,\sigma,b,c) = \left\{ \begin{array}{l@{\quad}l}
\frac{\phi\left(\frac{z-\mu}{\sigma}\right)}{\sigma\left[\Phi\left(\frac{c-\mu}{\sigma}\right)-\Phi\left(\frac{b-\mu}{\sigma}\right)\right]} & \mbox{if } z \in [b,c], \\
\noalign{\medskip} 0 & \mbox{if } z \not\in [b,c]
\end{array}
\right.  .%
\end{eqnarray*}
Pender (2015) derived an analytical formula for the moment of truncated Gaussian distribution, and points out that the expectation of a truncated Gaussian distribution is
\begin{equation*}
\E\left[X|b<X<c\right]=\mu+\sigma\frac{\phi\left(\frac{b-\mu}{\sigma}\right)-\phi\left(\frac{c-\mu}{\sigma}\right)}
{\Phi\left(\frac{c-\mu}{\sigma}\right)-\Phi\left(\frac{b-\mu}{\sigma}\right)}.
\end{equation*}
Suppose that $b$ is a finite value. By letting $c\to +\infty$, from the formula above, we have
\begin{equation}\label{equ:truncatenorm}
\E\left[X|X>b\right]=\mu+\sigma\frac{\phi\left(\frac{b-\mu}{\sigma}\right)}
{1-\Phi\left(\frac{b-\mu}{\sigma}\right)}.
\end{equation}

Now we prove Theorem \ref{thm:cvarGMM}.

\noindent\textbf{Proof.} We compute the expectation function as follows
\begin{eqnarray*}
\frac{1}{\alpha}
\E\left[[\eta-t]^+\right]+t&=& \frac{1}{\alpha}
\int_{t}^{+\infty}(z-t)p(z)dz+t\\
&=&\frac{1}{\alpha}
\int_{t}^{+\infty}zp(z)dz-\frac{1}{\alpha}
\int_{t}^{+\infty}t p(z)dz+t.
\end{eqnarray*}
The first term
\begin{eqnarray*}
\frac{1}{\alpha}
\int_{t}^{+\infty}zp(z)dz
&=&\frac{1}{\alpha}
\int_{t}^{+\infty}z\sum_{j=1}^K \pi_j \mathcal
{N}(\left.z\right|\mu_j,\sigma_j^2)dz\\
&=&\frac{1}{\alpha}\sum_{j=1}^K \left[\pi_j
\int_{t}^{+\infty}z \mathcal
{N}(\left.z\right|\mu_j,\sigma_j^2)dz\right]\\
&=&\frac{1}{\alpha}\sum_{j=1}^K \left[\pi_j
\E_{p_j}\left[\eta|\eta\ge t\right]\left[1-\Phi\left(\frac{t-\mu_j}{\sigma_j}\right)\right]\right]\\
&=&\frac{1}{\alpha}\sum_{j=1}^K \left[\pi_j\left[\mu_j+\sigma_j\frac{\phi\left(\frac{t-\mu_j}{\sigma_j}\right)-0}{1-\Phi\left(\frac{t-\mu_j}{\sigma_j}\right)}\right]
\left[1-\Phi\left(\frac{t-\mu_j}{\sigma_j}\right)\right]\right]\\
&=&\frac{1}{\alpha}\sum_{j=1}^K\pi_j\mu_j\left[1-\Phi\left(\frac{t-\mu_j}{\sigma_j}\right)\right]
+\frac{1}{\alpha}\sum_{j=1}^K\pi_j\sigma_j\phi\left(\frac{t-\mu_j}{\sigma_j}\right).
\end{eqnarray*}
In the above derivation, $\eta$ in the third equation follows a Gaussian distribution $\mathcal
{N}(\left.z\right|\mu_j,\sigma_j^2)$ and $\E_{p_j}$ denotes the expectation is taken with respect to $\mathcal
{N}(\left.z\right|\mu_j,\sigma_j^2)$. This equation follows from the definition of conditional expectation. The fourth equation follows from (\ref{equ:truncatenorm}). The last equation is a simple re-organization of the formula.

The second term
\begin{eqnarray*}
-\frac{1}{\alpha}
\int_{t}^{+\infty}t p(z)dz &=& -\frac{t}{\alpha}
\int_{t}^{+\infty}\sum_{j=1}^K \pi_j \mathcal
{N}(\left.z\right|\mu_j,\sigma_j^2)dz\\
&=& -\frac{t}{\alpha} \sum_{j=1}^K \pi_j \int_{t}^{+\infty} \mathcal
{N}(\left.z\right|\mu_j,\sigma_j^2)dz\\
&=& -\frac{t}{\alpha}\sum_{j=1}^K \pi_j \left[1-\Phi\left(\frac{t-\mu_j}{\sigma_j}\right)\right]\\
&=& -\frac{t}{\alpha}+\frac{t}{\alpha}\sum_{j=1}^K \pi_j \Phi\left(\frac{t-\mu_j}{\sigma_j}\right).
\end{eqnarray*}
Combining the equations above we obtain (\ref{equ:cvarGMM}). \hfill$\Box$

It is well known that the infimum in (\ref{CVaRdef}) can be attained at the corresponding VaR. As a measure of risk, VaR was first proposed by J. P. Morgan in the 1990s, see, e.g., J. P. Morgan (1997). It refers to the maximum potential loss suffered under a given confidence level. Suppose $\eta$ is a loss position and $\alpha\in(0,1)$ is the designated confidence level. The $1-\alpha$ VaR of $\eta$ is defined as
\begin{equation*}
\mbox{VaR}_{1-\alpha}\left(\eta\right):=\inf\left\{t\in \Re:
{\Pr}\left\{\eta\le t\right\}\ge 1-\alpha\right\}.
\end{equation*}
For the VaR under the GMM, Wang and Taaffe (2015) built the following result.
\begin{lemma}[Wang and Taaffe 2015]\label{lemma:VaR}
Suppose that $\eta$ follows the GMM with density (\ref{equ:mixGauss}). Then $\mbox{VaR}_{1-\alpha}(\eta)$ is the unique root of the following equation
\begin{equation}\label{equ:VaR}
\sum_{j=1}^K \pi_j \Phi\left(\frac{t-\mu_j}{\sigma_j}\right)=1-\alpha,
\end{equation}
where $\Phi(z)$ is the standard Gaussian cumulative distribution function.
\end{lemma}
Note that $\Phi(z)$ is a monotone function and can be evaluated by conventional softwares. Based on the result, a direct bisection search method can be used to search the root. From Theorem \ref{thm:cvarGMM} and Lemma \ref{lemma:VaR}, we can obtain the following proposition.
\begin{proposition}\label{pro:cvarGMM}
Suppose that $\eta$ follows a GMM with density (\ref{equ:mixGauss}). Let $t^*=\mbox{VaR}_{1-\alpha}(\eta)$. Then
\begin{equation}\label{equ:cvarGMMtstar}
\mbox{CVaR}_{1-\alpha}(\eta)=\frac{1}{\alpha} \sum_{j=1}^K \pi_j \mu_j \left[1-\Phi\left(\frac{t^*-\mu_j}{\sigma_j}\right)\right]+ \frac{1}{\alpha}  \sum_{j=1}^K \pi_j\sigma_j \phi\left(\frac{t^*-\mu_j}{\sigma_j}\right).
\end{equation}
\end{proposition}

\begin{proof}
Because $\eta$ follows a GMM which is a continuous distribution, by Rockafellar and Uryasev (2000), the infimum in (\ref{CVaRdef}) is attained at $t=t^*$. That is
\begin{equation*}
\mbox{CVaR}_{1-\alpha}(\eta)=\frac{1}{\alpha}\E\left[[\eta-t^*]^+\right]+t^*.
\end{equation*}
Plug $t=t^*$ into (\ref{equ:cvarGMM}). Note that $t^*$ satisfies (\ref{equ:VaR}). Thus we have
\begin{equation*}
-\frac{t^*}{\alpha}+\frac{t^*}{\alpha}\sum_{j=1}^K \pi_j \Phi\left(\frac{t^*-\mu_j}{\sigma_j}\right)+t^*=-\frac{t^*}{\alpha}+\frac{t^*}{\alpha}(1-\alpha)+t^*=0.
\end{equation*}
This implies the formulation of (\ref{equ:cvarGMMtstar}).
\end{proof}
Proposition \ref{pro:cvarGMM} provides a natural approach for computing CVaR. That is, we can first compute the VaR value $t^*$ by using Lemma \ref{lemma:VaR}, and then plug $t^*$ into (\ref{equ:cvarGMMtstar}) to obtain the CVaR. Because the functions $\Phi$ and $\phi$ can be evaluated via conventional softwares, we can treat them as deterministic functions. The approach suggests we can compute CVaR via very simple deterministic function evaluations. This could benefit the financial risk management practice.

When $K=1$, the GMM (\ref{equ:mixGauss}) degenerates to a Gaussian distribution (denoted as $\mathcal
{N}(\left.z\right|\mu,\sigma^2)$). From Proposition \ref{pro:cvarGMM}, we have
\begin{equation*}
\mbox{CVaR}_{1-\alpha}(\eta)=\frac{1}{\alpha} \mu \left[1-\Phi\left(\frac{t^*-\mu}{\sigma}\right)\right]+ \frac{1}{\alpha} \sigma \phi\left(\frac{t^*-\mu}{\sigma}\right).
\end{equation*}
From Lemma \ref{lemma:VaR}, we have
\begin{equation*}\label{equ:VaRNormal}
\Phi\left(\frac{t^*-\mu}{\sigma}\right)=1-\alpha\  \mbox{and} \ t^*=\mu+\sigma \Phi^{-1}(1-\alpha),
\end{equation*}
where $\Phi^{-1}$ is the inverse of $\Phi$. Combining the two equations above we obtain that
\begin{equation*}
\mbox{CVaR}_{1-\alpha}(\eta)=\mu + \frac{1}{\alpha} \sigma \phi\left(\Phi^{-1}(1-\alpha)\right).
\end{equation*}
This recovers the well known expression of the CVaR of a Gaussian distribution.

Based on Lemma \ref{lemma:VaR} and Proposition \ref{pro:cvarGMM}, we can obtain the following proposition.
\begin{proposition}\label{pro:cvarGK}
Suppose that the density of $\eta$ is
\begin{equation}\label{eqn:kernel1}
\hat p(z)=\frac{1}{nh}\sum_{j=1}^n {\cal K}\left(\frac{z-\eta^{(j)}}{h}\right),
\end{equation}
where $\eta^{(j)}, j=1,\cdots,n$ is the i.i.d. sample of $\eta$.
Then $t^*=\mbox{VaR}_{1-\alpha}(\eta)$ is the unique root of the following equation
\begin{equation*}
\sum_{j=1}^n \frac{1}{n} \Phi\left(\frac{t-\eta^{(j)}}{h}\right)=1-\alpha,
\end{equation*}
and
\begin{equation*}\label{equ:cvarGMMkernel}
\mbox{CVaR}_{1-\alpha}(\eta)=\frac{1}{n \alpha} \sum_{j=1}^n \eta^{(j)} \left[1-\Phi\left(\frac{t^*-\eta^{(j)}}{h}\right)\right]+ \frac{1}{n\alpha}  \sum_{j=1}^n h \phi\left(\frac{t^*-\eta^{(j)}}{h}\right).
\end{equation*}
\end{proposition}
Proposition \ref{pro:cvarGK} suggests when we use a Gaussian kernel density to fit the random loss, its VaR and CVaR can be calculated by an analytical approach.

Given the portfolio of $d$ assets with a loss vector $\xi$ and a $d$-dimensional decision vector $x$, a mean-CVaR model takes the following form
\begin{eqnarray}\label{cvarprogram}
&\displaystyle\mathop{\mbox{minimize}}_{x\in X} & \mbox{CVaR}_{1-\alpha}\left(\xi^{\rm T} x\right)\\
&\mbox{ subject to} & \E\left[\xi^{\rm T} x\right]\le r, \nonumber
\end{eqnarray}
where $r$ is a given constant. Problem (\ref{cvarprogram}) can be reformulated as the following problem
\begin{eqnarray}\label{cvarprogramexp}
&\displaystyle\mathop{\mbox{minimize}}_{x\in X, t\in \Re} & \frac{1}{\alpha}
\E\left[[\xi^{\rm T} x-t]^+\right]+t\\
&\mbox{ subject to} & \E\left[\xi\right]^{\rm T} x\le r. \nonumber
\end{eqnarray}
The sample average approximation (SAA) of Problem (\ref{cvarprogramexp}) can be reformulated as a linear program, see, e.g., Rockafellar and Uryasev (2000, 2002). Although the linear programming approach can approximately solve the optimization problem, the scale of the sample problem depends on the sample size. When the sample size increases, the number of decision variables and constraints increase in a linear order with respect to the size, making the optimization more time consuming. In this paper, we propose to transform Problem (\ref{cvarprogramexp}) under GMM to a deterministic optimization problem. We have the following theorem.
\begin{theorem}\label{thm:cvaropt}
Suppose that $\xi$ follows a GMM with density (\ref{equ:mixMGauss}). Then Problem (\ref{cvarprogramexp}) can be reformulated as
\begin{eqnarray}\label{cvarprogramclosed}
&\displaystyle\mathop{\mbox{minimize}}_{x\in X, t\in \Re} & \frac{1}{\alpha} \sum_{j=1}^K \pi_j \nu_j \left[1-\Phi\left(\frac{t-\nu_j}{\sigma_j}\right)\right]+ \frac{1}{\alpha}  \sum_{j=1}^K \pi_j\sigma_j \phi\left(\frac{t-\nu_j}{\sigma_j}\right)-\\
&& \frac{t}{\alpha}+\frac{t}{\alpha}\sum_{j=1}^K \pi_j \Phi\left(\frac{t-\nu_j}{\sigma_j}\right)+t\nonumber \\
&\mbox{ subject to} & \sum_{j=1}^K\pi_j\nu_j\le r, \nonumber
\end{eqnarray}
where $\nu_j=\mu_j^{\rm T}x$ and $\sigma_j=\left(x^{\rm T}\Sigma_jx\right)^{1/2}$.
Moreover, the objective function in Problem (\ref{cvarprogramclosed}) is convex in $(x,t)$ and thus Problem (\ref{cvarprogramclosed}) is a convex optimization problem.
\end{theorem}

\noindent\textbf{Proof.} Note that from Proposition \ref{pro:GMMLinear}, $\xi^{\rm T} x$ follows a univariate GMM. Then the reformulation follows from Theorem \ref{thm:cvarGMM}. To derive the convexity, we denote the objective functions in Problems (\ref{cvarprogramexp}) and (\ref{cvarprogramclosed}) by $f(x,t)$ and $g(x,t)$ respectively. We know that for any $(x,t)\in X\times \Re$, $f(x,t)=g(x,t)$. Moreover, $f(x,t)$ is convex in $(x,t)$. Therefore, $g(x,t)$ is also convex in $(x,t)$. This concludes the proof.
\hfill$\Box$

Theorem \ref{thm:cvaropt} suggests that we can obtain a convex reformulation with an analytical structure for Problem (\ref{cvarprogram}). This means we reduce the stochastic program to a deterministic optimization problem. Because the gradient of $\Phi$ and $\phi$ can be calculated analytically, by implementing the chain rule, we can express the gradient of the objective function in (\ref{cvarprogramclosed}) with respect to $x$ and $t$ in a closed form. Therefore, Problem (\ref{cvarprogramclosed}) can be solved by gradient based optimization algorithms.

Note that when $K=1$, the GMM degenerates to a Gaussian distribution (denoted as $\mathcal
{N}(\left.z\right|\mu,\Sigma)$). The objective function becomes
\[\mbox{CVaR}_{1-\alpha}\left(\xi^{\rm T} x\right)=\mu^{\rm T}x+
\alpha^{-1}\phi(\Phi^{-1}(1-\alpha))\sqrt{x^{\rm T}\Sigma x}.
\]
The reformulated deterministic problem is a second order cone
program (SOCP), which can be solved efficiently using conventional
software, e.g., CVX package (Grant and Boyd (2013)), or more specific softwares, e.g.,
Mosek and SeDuMi. This recovers a well known result for CVaR of portfolio optimization under Gaussian distribution.

The reformulation in Theorem \ref{thm:cvaropt} can be directly applied for the Gaussian kernel density. We summarize the result in the following proposition.
\begin{proposition}\label{pro:CVaRKernel}
Suppose that $\xi$ follows a GMM with density (\ref{eqn:kernel}). Then Problem (\ref{cvarprogramexp}) can be reformulated as Problem (\ref{cvarprogramclosed}) with $\pi_j=\frac{1}{n}$, $\nu_j={\xi^{(j)}}^{\rm T}x$ and $\sigma_j=\left(h^2 x^{\rm T}x\right)^{1/2}$.
\end{proposition}

Unlike the mean--variance case, the CVaR reformulation under the Gaussian kernel density does not separate into an empirical CVaR objective plus an additive $l_2$ penalty.  Its regularization effect is implicit: the bandwidth enters every projected mixture component through the standard deviation $\sigma_j=h\lVert x\rVert_2$.  Consequently, the Gaussian kernel smoothing imposes a larger tail-risk adjustment on portfolios with larger $\lVert x\rVert_2$ and creates a diversification--bias tradeoff through the Gaussian tail terms.

\section{Entropic Risk Measure}\label{sec:ERM}

As the third risk measure, we now consider the entropic risk measure (ERM), which is a representative of convex risk measurement.
F\"{o}llmer and Schied (2004) provided the detailed derivation of ERM. For a random loss position $\eta$ satisfying $\E[\exp\{\gamma\eta\}]<\infty$ with a risk-aversion parameter $\gamma>0$, it is defined as 
\begin{equation*}
\operatorname{ERM}_{\gamma}(\eta)=\frac{1}{\gamma}\log \E\left[\exp\left\{\gamma \eta\right\}\right].
\end{equation*}
For the GMM, we have the following proposition.
\begin{proposition}\label{pro:ERM}
Suppose that $\eta$ follows a GMM with density (\ref{equ:mixGauss}). Then
\begin{equation*}
\operatorname{ERM}_{\gamma}(\eta)=\frac{1}{\gamma}\log\left(\sum_{j=1}^K\pi_j\exp\left\{\gamma\mu_j+\frac{1}{2}\gamma^2\sigma_j^2\right\}\right).
\end{equation*}
\end{proposition}
\noindent\textbf{Proof.} For a Gaussian distribution $X\sim \mathcal
{N}(\left.z\right|\mu,\sigma^2)$, the moment generating function of $X$ is
\begin{equation*}
M_X(t)=\E\left[\exp\left\{t X\right\}\right]=\exp\left\{\mu t+\frac{1}{2}\sigma^2t^2\right\}.
\end{equation*}
Then
\begin{eqnarray*}
\operatorname{ERM}_{\gamma}(\eta)&=&\frac{1}{\gamma}\log \left(\int_{-\infty}^{+\infty}\exp\left\{\gamma z\right\}\sum_{j=1}^K \pi_j \mathcal
{N}(\left.z\right|\mu_j,\sigma_j^2)dz\right)\\
&=& \frac{1}{\gamma}\log \left(\sum_{j=1}^K \pi_j \int_{-\infty}^{+\infty}\exp\left\{\gamma z\right\}\mathcal
{N}(\left.z\right|\mu_j,\sigma_j^2)dz\right)\\
&=& \frac{1}{\gamma}\log \left(\sum_{j=1}^K \pi_j \exp\left\{\gamma\mu_j+\frac{1}{2}\gamma^2\sigma_j^2\right\}\right).
\end{eqnarray*}
This concludes the proof. \hfill$\Box$

Proposition \ref{pro:ERM} shows that we can evaluate the ERM in an analytical way, which is very efficient. When $K=1$, the GMM degenerates to $\mathcal{N}(\left.z\right|\mu,\sigma^2)$. By Proposition \ref{pro:ERM}, $\operatorname{ERM}_{\gamma}(\eta)=\mu+\frac{1}{2}\gamma\sigma^2$, which is a weighted sum of the mean and the variance. Similarly, based on Proposition \ref{pro:ERM}, we can derive an analytical expression for the ERM under the Gaussian kernel density.

We also consider a portfolio optimization problem using the ERM as the risk measure. Specifically, consider the following mean-ERM problem
\begin{eqnarray}\label{ERMprogram}
&\displaystyle\mathop{\mbox{minimize}}_{x\in X} & \operatorname{ERM}_{\gamma}\left(\xi^{\rm T} x\right)\\
&\mbox{ subject to} & \E\left[\xi^{\rm T} x\right]\le r. \nonumber
\end{eqnarray}
From Proposition \ref{pro:ERM}, the problem can be reformulated as
\begin{eqnarray}\label{ERMprogramclosed}
&\displaystyle\mathop{\mbox{minimize}}_{x\in X} & \frac{1}{\gamma}\log\left(\sum_{j=1}^K\pi_j\exp\left\{\gamma\nu_j+\frac{1}{2}\gamma^2\sigma_j^2\right\}\right)\\
&\mbox{ subject to} & \sum_{j=1}^K\pi_j\nu_j\le r, \nonumber
\end{eqnarray}
where $\nu_j$ and $\sigma_j$ are the same as in Theorem \ref{thm:cvaropt}. Note that Problem (\ref{ERMprogram}) is not a standard stochastic program, because the expectation is embedded in the $\log$ function. However, we can still use the following sample problem to approximate Problem (\ref{ERMprogram}):
\begin{eqnarray}\label{ERMSAA}
&\displaystyle\mathop{\mbox{minimize}}_{x\in X} & \frac{1}{\gamma}\log\left(\frac{1}{n}\sum_{j=1}^n\exp\left\{\gamma {\xi^{(j)}}^{\rm T} x\right\}\right) \\
&\mbox{ subject to} & \frac{1}{n}\sum_{j=1}^n{\xi^{(j)}}^{\rm T} x\le r, \nonumber
\end{eqnarray}
which is a nonlinear optimization problem. Note that the reformulation (\ref{ERMprogramclosed}) is a deterministic optimization problem. Solving it is much faster than solving Problem (\ref{ERMSAA}) if the number of components $K$ is significantly smaller than the sample size $n$. Using a similar argument as for Theorem \ref{thm:mvregu}, we can build the following proposition. 
\begin{proposition}
Suppose that $\xi$ follows density (\ref{eqn:kernel}). Then Problem (\ref{ERMprogram}) can be reformulated as
\begin{eqnarray}\label{ERMSAAKernel}
&\displaystyle\mathop{\mbox{minimize}}_{x\in X} & \frac{1}{\gamma}\log\left(\frac{1}{n}\sum_{j=1}^n\exp\left\{\gamma {\xi^{(j)}}^{\rm T} x\right\}\right)+\frac{1}{2}\gamma h^2x^{\rm T}x  \\
&\mbox{ subject to} & \frac{1}{n}\sum_{j=1}^n{\xi^{(j)}}^{\rm T} x\le r. \nonumber
\end{eqnarray}
\end{proposition}
Again, we see that Problem (\ref{ERMSAAKernel}) differs from Problem (\ref{ERMSAA}) only by a quadratic term of $x$, which can be viewed as a regularization term. This suggests that for the mean-ERM problem, using a Gaussian kernel density based on a set of sample from the random vector will result in a portfolio selection model (i.e., Problem (\ref{ERMSAAKernel})) that may have more stable solution than the SAA model (i.e., Problem (\ref{ERMSAA})) that directly uses the sample.

\section{Convex Approximations of CCPs}\label{sec:CACCP}

In contrast to the coherent risk measure and the convex risk measure, VaR typically could not preserve the convexity. The portfolio optimization problem with a VaR constraint is equivalent to a CCP. In this subsection, we consider a slightly more general expression for the loss function. Consider the following CCP
\begin{eqnarray}\label{eq:ccp:lp}
&\displaystyle\mathop{\mbox{minimize}}_{x\in X} & h(x)\\
&\mbox{ subject to} & {\Pr}\left\{f_{0}(x)+f(x)^{\rm T} \xi
\le 0\right\}\ge 1-\alpha, \label{eq:ccp:lpc} \nonumber %
\end{eqnarray}
where $f_0(x)$ is a real valued function of $x$ and $f(x)=\left(f_1(x),\cdots,f_d(x)\right)^{\rm T}\in\mathbb{R}^d$ with $f_i(x)$ being real valued functions of $x$. Hu et al. (2022) studied CCPs with the form of (\ref{eq:ccp:lp}) under the GMM, and proposed both gradient-based nonlinear optimization and branch-and-bound algorithms. Another widely studied approach in the literature is to consider a convex approximation of Problem (\ref{eq:ccp:lp}). Nemirovski and Shapiro (2006) studied a generating function scheme for constructing convex approximations. They showed that the following CVaR approximation of Problem (\ref{eq:ccp:lp})
\begin{eqnarray}\label{eq:ccp:lp:CVaR}
&\displaystyle\mathop{\mbox{minimize}}_{x\in X} & h(x)\\
&\mbox{ subject to} & \mbox{CVaR}_{1-\alpha}\left(f_{0}(x)+f(x)^{\rm T} \xi \right)\le 0 \nonumber %
\end{eqnarray}
is the best (least conservative) under this scheme. But since the CVaR approximation in general does not admit a closed deterministic form, they proposed further another approximation called Bernstein approximation. In this section, we show that if the input distribution is modeled as a GMM, the CVaR approximation admits an analytical structure and thus can be solved by deterministic optimization techniques. We have the following proposition.
\begin{proposition}
Suppose that $\xi$ follows a GMM with density (\ref{equ:mixMGauss}). Then Problem (\ref{eq:ccp:lp:CVaR}) is equivalent to
\begin{eqnarray}\label{eq:ccp:CVaR:ref}
&\displaystyle\mathop{\mbox{minimize}}_{x\in X, t\in \Re} & h(x)\\
&\mbox{ subject to} & \frac{1}{\alpha} \sum_{j=1}^K \pi_j \nu_j \left[1-\Phi\left(\frac{t-\nu_j}{\sigma_j}\right)\right]+ \frac{1}{\alpha}  \sum_{j=1}^K \pi_j\sigma_j \phi\left(\frac{t-\nu_j}{\sigma_j}\right)- \nonumber\\
&& \frac{t}{\alpha}+\frac{t}{\alpha}\sum_{j=1}^K \pi_j \Phi\left(\frac{t-\nu_j}{\sigma_j}\right)+t \le 0 \nonumber. \label{eq:ccp:lpc:CVaR}%
\end{eqnarray}
where $\nu_j=f_{0}(x)+\mu_j^{\rm T}f(x)$ and $\sigma_j=\left(f(x)^{\rm T}\Sigma_jf(x)\right)^{1/2}$. If moreover, $h(x)$ is convex in $x$, $f(x)$ is linear in $x$ and $f_0$ is convex in $x$, then Problem (\ref{eq:ccp:CVaR:ref}) is a convex optimization problem.
\end{proposition}
\noindent\textbf{Proof.} Noting Proposition \ref{pro:GMMLinear} and the definition (\ref{CVaRdef}) of CVaR, Problem (\ref{eq:ccp:lp:CVaR}) can be written as
\begin{eqnarray*}
&\displaystyle\mathop{\mbox{minimize}}_{x\in X, t\in \Re} & h(x)\\
&\mbox{ subject to} & \frac{1}{\alpha} \E\left[[f_{0}(x)+f(x)^{\rm T} \xi-t]^+\right]+t\le 0. \nonumber
\end{eqnarray*}
By Theorem \ref{thm:cvarGMM}, we can immediately obtain Problem (\ref{eq:ccp:lp:CVaR}) is equivalent to Problem (\ref{eq:ccp:CVaR:ref}). For every $\xi$, $f_{0}(x)+f(x)^{\rm T} \xi$ is convex in $x$. Then $\frac{1}{\alpha} \E\left[[f_{0}(x)+f(x)^{\rm T} \xi-t]^+\right]+t$ is convex in $(x,t)$. The convexity then follows from the equivalence between $\frac{1}{\alpha} \E\left[[f_{0}(x)+f(x)^{\rm T} \xi-t]^+\right]+t$ and the constraint function of Problem (\ref{eq:ccp:CVaR:ref}). \hfill$\Box$

The Bernstein approximation under GMM also admits an analytical expression. Based on the entropic risk measure, we consider the Bernstein approximation of Nemirovski and Shapiro (2006). Let $y=\left[y_0, y_1,\cdots,y_d\right]$ and
\begin{equation*}
\Psi(y):=\log\left(\E\left[\exp\left\{y_0+\sum_{i=1}^d\xi_iy_i\right\}\right]\right).
\end{equation*}
It is actually the entropic risk measure of $y_0+\sum_{i=1}^d\xi_iy_i$. Let further $y_0=f_{0}(x)$ and $y_i=f_{i}(x)$. Nemirovski and Shapiro (2006) showed that
\begin{equation}\label{equ:Bernstein}
\inf_{t>0}\left[t\Psi(t^{-1} y)-t\log \alpha\right]\le 0 \ \ {\mbox {implies}}\ \ {\Pr}\left\{f_{0}(x)+f(x)^{\rm T} \xi
> 0\right\}\le \alpha.
\end{equation}
Nemirovski and Shapiro (2006) made the assumptions that the elements of $\xi$ are independent and that $\xi$ has a affine structure. In the Bernstein approximation, one needs to know the moment generating functions of each $\xi_i$. This may have restrictions when using a parametric family to model the distribution of $\xi$ because the moment generating function may not be easy to obtain. In this paper we suggest using GMM to model the distribution of each element of $\xi$. Specifically, suppose they take the following form.
\begin{equation}\label{equ:marginalGMM}
p_i(z)=\sum_{h=1}^{K_i} \pi_{i_h} \mathcal
{N}(\left.z\right|\mu_{i_h},\sigma_{i_h}^2),\ \ i=1,\cdots, d.
\end{equation}
Note that the numbers of components $K_i, i=1,\cdots, d$ in (\ref{equ:marginalGMM}) could be different. As illustrated in the previous section, the moment generating function of a GMM has an analytical expression. Then the left constraint in (\ref{equ:Bernstein}) can be written as
\begin{equation*}
\inf_{t>0} \left[y_0+t \sum_{i=1}^d \log \left(\sum_{h=1}^{K_i}\pi_{i_h}\exp\left\{t^{-1} \mu_{i_h}y_i+\frac{1}{2}\sigma_{i_h}^2t^{-2}y_i^2\right\}\right)-t\log \alpha\right] \le 0.
\end{equation*}
Similarly we can relax $t$ as a decision variable and use nonlinear optimization algorithms to solve the reformulation.

When we use GMM to conduct input modeling, we show that Bernstein approximation can also be used for the dependent case. Suppose that $\xi$ follows a GMM with density given by (\ref{equ:mixMGauss}). We can express the Bernstein approximation as follows
\begin{eqnarray}\label{equ:Bernstein:GMM}
&\displaystyle\mathop{\mbox{minimize}}_{x\in X} & h(x)\\
&\mbox{ subject to} & \inf_{t>0} \left[t \log\left(\sum_{j=1}^K\pi_j\exp\left\{t^{-1} \nu_j+\frac{1}{2}\sigma_j^2\right\}\right)-t\log \alpha\right]\le 0, \nonumber
\end{eqnarray}
where
\begin{equation*}
\nu_j=f_{0}(x)+\mu_j^{\rm T}f(x)\ \ {\mbox {and} } \ \ \sigma_j=\left(\frac{f(x)^{\rm T}\Sigma_jf(x)}{t^2}\right)^{1/2}.
\end{equation*}
Problem (\ref{equ:Bernstein:GMM}) is a deterministic optimization problem. In the next section, we numerically illustrate the feasible-set ordering and compare the conservatism of the CVaR and Bernstein approximations.

\section{Numerical Study}\label{sec:num}

This section examines the numerical implications of the analytical results developed above.  The purpose is not to establish a universal performance ranking among input models.  Instead, we investigate four questions that follow directly from the theory: (i) how GMM, Gaussian kernel, Gaussian, and empirical input models behave in a common out-of-sample portfolio experiment, including their sensitivity to the required mean-return level; (ii) whether the Gaussian-kernel bandwidth exhibits the regularization mechanism in Section~\ref{sec:MV}; (iii) how sample size and bandwidth jointly affect finite-sample risk under a calibrated GMM; and (iv) whether the CVaR approximation is less conservative than the Bernstein approximation.  To avoid redundancy, the following experiments focus primarily on CVaR, with variance used as a complementary risk metric where it directly illustrates the Gaussian-kernel regularization mechanism.

\subsection{Data and Experimental Design}

We use daily adjusted closing prices from Yahoo Finance.  The initial universe is the 503 securities in the Wikipedia snapshot of the current S\&P~500 constituents retrieved on July 16, 2026. Stock prices are collected from January 3, 2007 through June 30, 2026. Four hundred securities have a price history beginning no later than January 10, 2007 and ending on June 30, 2026. We select 30 stocks across the 11 Global Industry Classification
Standard (GICS) sectors in proportion to the number of eligible firms and sample firms uniformly within each sector. The selected stocks are reported in Table~\ref{tab:assets}. The selection is fixed before model fitting, and every method is evaluated on the same stocks and dates. The resulting panel contains 4,903 common price observations and 4,902 daily simple-return observations. We define the loss vector as the negative simple return. No observation is winsorized or deleted.

This stock selection uses current index constituents and therefore contains survivorship bias.  It is suitable for a controlled comparison of input and optimization methods, but it should not be interpreted as a point-in-time backtest of historical S\&P~500 membership.

\begin{table}[!htbp]
\centering
\caption{Selected stocks by GICS sector for the main experiment}
\label{tab:assets}
\begin{tabular}{ll}
\hline
GICS sector & Tickers\\
\hline
Communication Services & DIS\\
Consumer Discretionary & HD, NKE, RCL\\
Consumer Staples & BG, PEP\\
Energy & BKR\\
Financials & HIG, NDAQ, PFG, TRV, WTW\\
Health Care & CAH, DVA, EW, HUM\\
Industrials & GE, IEX, ITW, LHX, ROL\\
Information Technology & ADI, CTSH, STX, WDC\\
Materials & NEM\\
Real Estate & ARE, DOC\\
Utilities & ETR, SRE\\
\hline
\end{tabular}
\end{table}

For the main experiment, all methods use the same rolling design. Each estimation window contains 1,250 trading days and is followed by an out-of-sample holding period of 63 trading days. Because the sample ends on June 30, 2026, the final holding period is slightly shorter, comprising 61 trading days. This produces 58 non-overlapping out-of-sample holding periods and 3,652 out-of-sample daily returns from December 19, 2011 through June 30, 2026. Portfolios are long-only and fully invested. In the primary specification, the empirical mean return in each estimation window is required to be at least that of the equal-weight ($1/d, d=30$) portfolio. Lower and higher requirements are examined as sensitivity checks. We set the CVaR tail probability to $\alpha=0.05$, corresponding to 95\% CVaR. In every estimation window, the GMM component number is selected by Bayesian information criterion (BIC) from $K\in\{1,2,3,4\}$. 
For kernel tuning in window $t$, let $\widehat{\sigma}_{i,t}$ denote the
sample standard deviation of the daily losses of asset $i$ in that window,
and define
\[
h_{0,t}
=
n^{-1/(d+4)}
\operatorname{median}_{i}
\{\widehat{\sigma}_{i,t}\}.
\]
We consider five candidate bandwidths,
\[
h\in h_{0,t}\times\{0.5,0.7,1.0,1.4,2.0\}.
\]
For each candidate bandwidth, we fit the Gaussian kernel density model on
three expanding sets of earlier observations and calculate the log-likelihood
score for the observations that follow. We then choose the bandwidth with the
highest average score across the three evaluations.
The equal-weight portfolio is included as a fixed, non-optimized benchmark.
For SAA, Gaussian, GMM, and Kernel, portfolio weights are obtained by solving
the same CVaR optimization problem over a common feasible set. The GMM
parameters are estimated using the expectation-maximization (EM) algorithm. 
All computations are implemented in Python~3.12 using SciPy~1.13.1 and scikit-learn~1.5.1, with analytical gradients for the deterministic GMM formulations.

\subsection{Rolling Portfolio Performance and Return-Target Sensitivity}

We define the equal-weight portfolio's training-window mean return as
\[
q_t^{\rm EW}=-\widehat\mu_{{\rm loss},t}^{\rm T}x^{\rm EW}
\]
and repeat all four optimizations after imposing
\[
-\widehat\mu_{{\rm loss},t}^{\rm T}x\ge c q_t^{\rm EW},
\qquad c\in\{0.5,1.0,1.5\}.
\]
The primary specification sets $c=1$, so that every optimized portfolio is required to attain at least the training-window mean return of the equal-weight portfolio.  The values $c=0.5$ and $c=1.5$ provide loose and strict sensitivity specifications.  Each target uses only the corresponding 1,250-day training window, and all four optimized methods use the same target in a given window.  The GMM component number and the kernel bandwidth selected from the same training data are held fixed across the three return requirements so that the comparison isolates the effect of the return target.  All four optimization models are feasible in all 58 windows at every level.  BIC selects $K=2$ in all 58 windows.  This stable selection is consistent with a two-regime representation over five-year estimation windows, but it does not imply that GMM must produce the lowest optimized risk.

At the start of each out-of-sample interval, the portfolio is rebalanced to the optimized target weights and is then held without further rebalancing until the next scheduled date.  The daily portfolio returns therefore reflect the price-drifted weights within the holding period.  For each method and target, the 3,652 out-of-sample daily returns are concatenated in chronological order.  Mean return and sample volatility are reported at the daily frequency, CVaR is computed from the corresponding pooled daily losses at the 95\% confidence level, and maximum drawdown is computed from the concatenated return path.  At rebalancing date $t$, let $x_t=(x_{1,t},\ldots,x_{d,t})^{\rm T}$ denote the target portfolio weight vector.  Its effective number of assets is
\[
N_{{\rm eff},t}=\frac{1}{\sum_{i=1}^{d}x_{i,t}^{2}}.
\]
Let $R_{i,s}$ denote the adjusted simple return of asset $i$ on trading day $s$.  To account for price drift during the preceding holding period $\mathcal H_{t-1}$, define the asset-level gross return and the corresponding pre-rebalancing weight by
\[
g_{i,t-1}=\prod_{s\in\mathcal H_{t-1}}(1+R_{i,s}),
\qquad
x_{i,t^-}=\frac{x_{i,t-1}g_{i,t-1}}
{\sum_{j=1}^{d}x_{j,t-1}g_{j,t-1}}.
\]
Let $x_{t^-}=(x_{1,t^-},\ldots,x_{d,t^-})^{\rm T}$ denote the corresponding pre-rebalancing weight vector.
The drift-adjusted one-way turnover is then
\[
{\rm Turnover}_t=\frac{1}{2}\lVert x_t-x_{t^-}\rVert_1.
\]
Table~\ref{tab:returntarget} reports the average effective asset count across the 58 estimation windows and the average turnover across the 57 transitions after the first window. Although the equal-weight portfolio always targets $x_t=(1/d,\ldots,1/d)$, its pre-rebalancing weights generally differ from $1/d$ after price movements, so restoring equal weights incurs positive turnover.

\begin{table}[!htbp]
\centering
\caption{Rolling out-of-sample performance under equal-weight-relative mean-return requirements}
\label{tab:returntarget}
\scriptsize
\setlength{\tabcolsep}{3.6pt}
\begin{tabular}{llrrrrrr}
\hline
Target & Method & Mean return & Volatility & CVaR & Max. drawdown & Turnover & Eff. assets\\
\hline
\multicolumn{8}{l}{\it Non-optimized benchmark}\\
-- & Equal-weight & 0.000674 & 0.010493 & 0.024127 & $-0.3762$ & 0.0428 & 30.00\\
\hline
\multicolumn{8}{l}{\it CVaR-optimized portfolios}\\
$0.5q_t^{\rm EW}$
 & SAA      & 0.000537 & 0.009195 & 0.020400 & $-0.3243$ & 0.1071 & 5.91\\
 & Gaussian & 0.000509 & 0.009170 & 0.020497 & $-0.3323$ & 0.0720 & 6.74\\
 & GMM      & 0.000533 & 0.009378 & 0.021069 & $-0.3297$ & 0.0895 & 6.61\\
 & Kernel   & 0.000534 & 0.009175 & 0.020571 & $-0.3338$ & 0.0740 & 11.52\\
\hline
$q_t^{\rm EW}$
 & SAA      & 0.000585 & 0.009323 & 0.020825 & $-0.3243$ & 0.1497 & 6.32\\
 & Gaussian & 0.000555 & 0.009316 & 0.020930 & $-0.3323$ & 0.1079 & 7.26\\
 & GMM      & 0.000576 & 0.009497 & 0.021406 & $-0.3297$ & 0.1205 & 7.06\\
 & Kernel   & 0.000575 & 0.009262 & 0.020800 & $-0.3338$ & 0.0974 & 11.71\\
\hline
$1.5q_t^{\rm EW}$
 & SAA      & 0.000650 & 0.010734 & 0.024463 & $-0.3332$ & 0.2880 & 5.45\\
 & Gaussian & 0.000637 & 0.010662 & 0.024193 & $-0.3416$ & 0.2679 & 6.17\\
 & GMM      & 0.000664 & 0.010800 & 0.024558 & $-0.3521$ & 0.2636 & 5.89\\
 & Kernel   & 0.000639 & 0.010530 & 0.023955 & $-0.3252$ & 0.2449 & 8.01\\
\hline
\end{tabular}
\end{table}

Under the primary equal-weight target, Kernel has the lowest pooled CVaR, but its value differs from SAA by only $2.58\times10^{-5}$. Kernel is also the most diversified and has the lowest turnover among the optimized methods. The loose requirement is rarely binding and produces the lowest CVaR levels. SAA has the lowest CVaR, while Gaussian has marginally lower volatility and turnover than Kernel. Under the strict target, the constraint binds in at least 94.8\% of the windows for every method, and CVaR and turnover increase markedly. Kernel then has the lowest CVaR and turnover, the smallest maximum drawdown, and the largest effective asset count among the optimized methods. Hence the risk ranking depends on the required return, while Kernel remains the most diversified optimized method at all three levels and has the lowest turnover under the primary and strict requirements. The higher training targets increase the realized mean return of each method relative to its own loose-target result, but they do not guarantee an out-of-sample return above the equal-weight portfolio.

\subsection{Gaussian-kernel Regularization}

\subsubsection{Rolling Out-of-Sample Analysis under the Mean--Variance Model}

We next examine the mechanism in Problem~(\ref{vprogramkernel}).  In each of the 58 estimation windows, all portfolios are long-only and fully invested and satisfy the common return requirement
\[
\widehat\mu_{{\rm loss},t}^{\rm T}x
\leq \widehat\mu_{{\rm loss},t}^{\rm T}x^{\rm EW}.
\]
Let $\widehat\Sigma_t$ denote the sample covariance matrix in estimation window $t$.  With $n=1{,}250$ and $d=30$, we define the window-specific reference bandwidth as
\[
h_{0,t}=n^{-1/(d+4)}
\operatorname{median}_{i}\{\widehat\sigma_{i,t}\}.
\]
For each multiplier $m\in\{0,0.25,0.5,1,1.5,2\}$, we set $h_t=mh_{0,t}$ and solve the mean--variance problem with covariance matrix $\widehat\Sigma_t+h_t^2I_d$.  Thus every multiplier in a given window is evaluated over the same feasible set, and $h_t=0$ is the unregularized empirical mean-variance benchmark.
For a positive-definite matrix $A$, define its spectral condition number as $\kappa(A)=\lambda_{\max}(A)/\lambda_{\min}(A)$. For each multiplier, Table~\ref{tab:kernelreg} reports the average of $\kappa(\widehat\Sigma_t+h_t^2I_d)$ across the 58 estimation windows. Maximum weight and effective asset count are likewise averaged across those windows. And turnover is averaged across the 57 consecutive-window transitions. To match Table~\ref{tab:returntarget}, pooled out-of-sample volatility is the sample standard deviation of the 3,652 buy-and-hold daily portfolio returns concatenated in chronological order.
Table~\ref{tab:kernelreg} displays a systematic regularization pattern. From multiplier 0 to 2, the average covariance condition number falls by 93.9\%, the effective number of assets rises from 7.25 to 21.44, the maximum weight falls from 0.2873 to 0.0793, and drift-adjusted turnover falls from 0.1099 to 0.0551. Pooled out-of-sample volatility is U-shaped: it falls from 0.009315 without regularization to its minimum of 0.009266 at multiplier 1, then rises to 0.009442 at multiplier 2. This is consistent with the bias--variance tradeoff induced by regularization. It does not imply that a larger bandwidth is always preferable.

\begin{table}[!htbp]
\centering
\caption{Gaussian-kernel bandwidth and regularization effects}
\label{tab:kernelreg}
\begin{tabular}{rrrrrr}
\hline
Bandwidth multiplier & Condition no. & Max. weight & Eff. assets & Turnover & Pooled vol.\\
\hline
0.00 & 105.82 & 0.2873 & 7.25 & 0.1099 & 0.009315\\
0.25 & 82.33  & 0.2584 & 8.05 & 0.1065 & 0.009297\\
0.50 & 49.70  & 0.2034 & 9.98 & 0.0983 & 0.009272\\
1.00 & 19.73  & 0.1320 & 14.42 & 0.0774 & 0.009266\\
1.50 & 10.25  & 0.0984 & 18.39 & 0.0644 & 0.009337\\
2.00 & 6.41   & 0.0793 & 21.44 & 0.0551 & 0.009442\\
\hline
\end{tabular}
\end{table}

\begin{figure}[!htbp]
\centering
\includegraphics[width=0.98\textwidth]{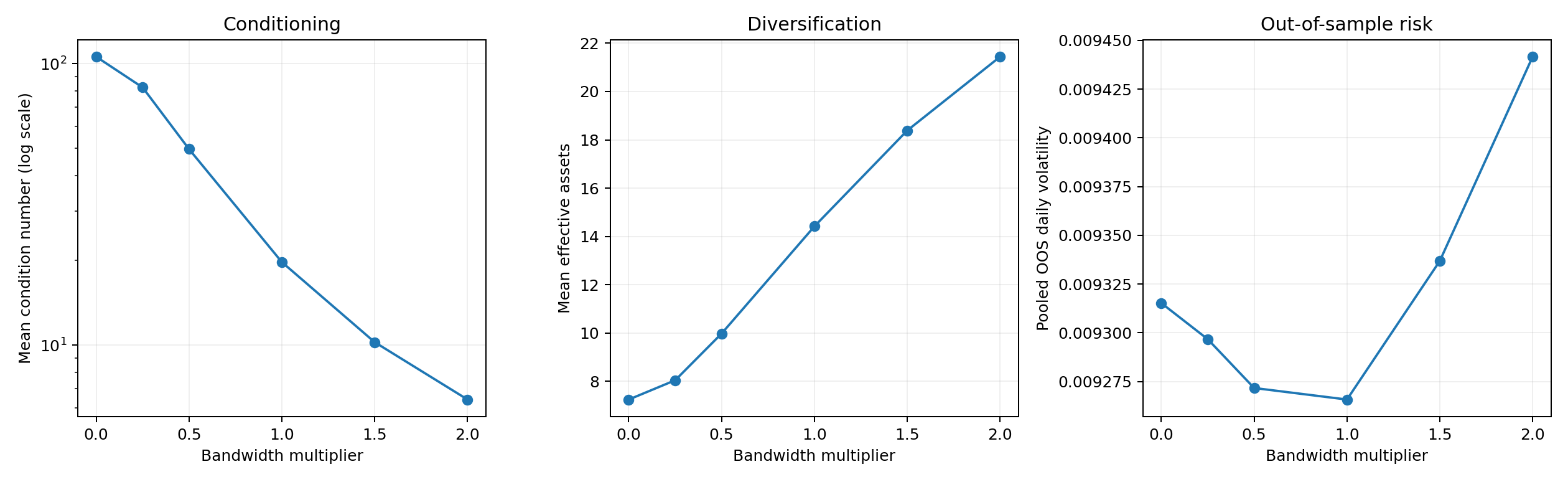}
\caption{Numerical conditioning, diversification, and pooled out-of-sample daily volatility as the Gaussian-kernel bandwidth increases.}
\label{fig:kernelregularization}
\end{figure}

\subsubsection{Simulation Analysis under Mean--CVaR Model}

The rolling experiment cannot reveal the true portfolio risk because the true distribution is unknown. We therefore complement it with a controlled simulation. We use all 4,902 observed 30-dimensional loss vectors to fit the GMM
in (\ref{equ:mixMGauss}) with $K=2$. We then treat the fitted GMM as
the true distribution in the simulation. In each of 50 replications, we generate 20,000 loss vectors from the fitted
GMM and use the first $n$ vectors as the training sample, where
\[
n\in\{30,60,120,250,500,1250,2500,5000,10000,20000\}.
\]
For each sample size $n$, we construct four input distributions from the
simulated training sample: SAA, a single
multivariate Gaussian distribution, a GMM with $K=2$, and the Gaussian
kernel density. When $n=d$, the unregularized sample covariance matrix is singular.
For numerical stability, we add $10^{-8}I_d$ to the Gaussian covariance
estimate and to each GMM component covariance estimate. This fixed
numerical adjustment is used at every sample size and is independent of
the Gaussian-kernel bandwidth.

\begin{figure}[!htbp]
\centering
\includegraphics[width=0.99\textwidth]{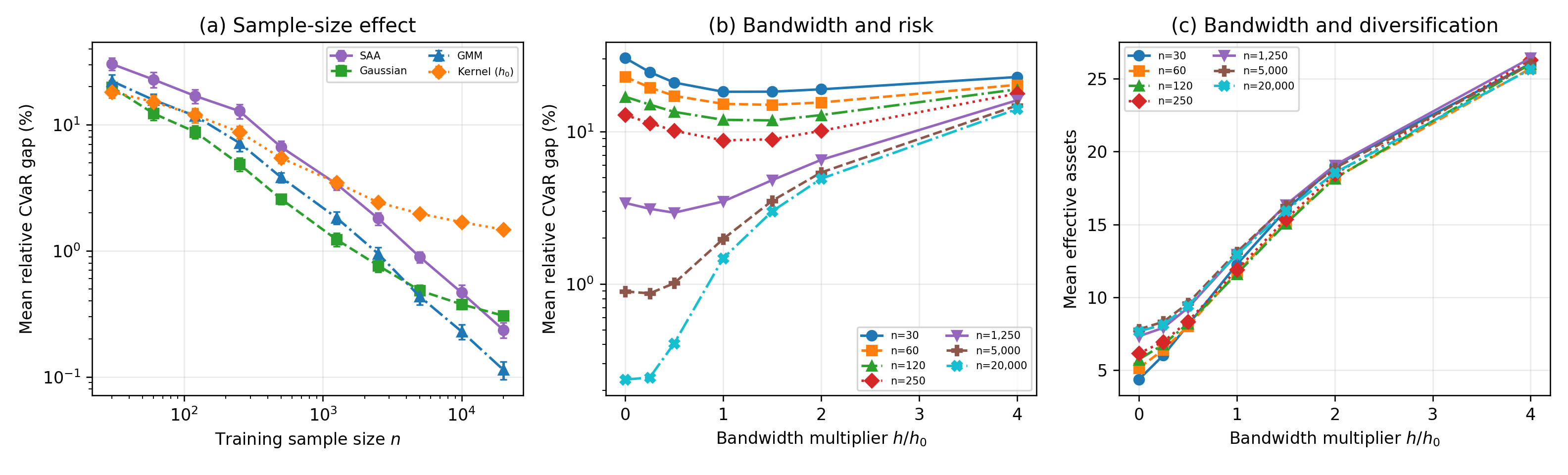}
\caption{Calibrated-GMM simulation.  Panel (a) reports the mean relative true-CVaR gap from the portfolio under the true distribution for all ten sample sizes. Panels (b)--(c) report the relative risk gap and effective number of assets over the kernel bandwidth grid for the selected sample sizes $n\in\{30,60,120,250,1250,5000,20000\}$.}
\label{fig:simulationnh}
\end{figure}

For Kernel, let $\widehat\sigma_i$ denote the sample standard deviation of
the losses of asset $i$ in the simulated training sample, and define
\[
h_0=n^{-1/(d+4)}
\operatorname{median}_{i}\{\widehat\sigma_i\}.
\]
and consider $h/h_0\in\{0,0.25,0.5,1,1.5,2,4\}$, where $h=0$ is SAA. Because the true distribution is known, its analytical GMM formula gives the true CVaR of every estimated portfolio. Let $x^\star$ denote the portfolio that minimizes CVaR
under the true distribution and $\widehat{x}$ denote the portfolio
obtained by minimizing CVaR under the distribution estimated from a simulated
training sample. Let ${\rm CVaR}_{\rm true}(x)$ denote the CVaR of portfolio
$x$ evaluated under the true distribution. We define the relative CVaR optimality gap of $\widehat x$ by
\[
{\rm Relative\ gap}(\widehat x)
=\frac{{\rm CVaR}_{\rm true}(\widehat x)-{\rm CVaR}_{\rm true}(x^\star)}
{{\rm CVaR}_{\rm true}(x^\star)}\times100\%,
\]
where ${\rm CVaR}_{\rm true}(x^\star)=0.023601$.  In Figure \ref{fig:simulationnh}(a), the error bars are pointwise 95\% Monte Carlo confidence intervals for the mean relative gap, computed as the estimated mean plus or minus 1.96 Monte Carlo standard errors.  Figure \ref{fig:simulationnh}(b)--(c) report replication means without error bars.

Figure~\ref{fig:simulationnh}(a) shows that all four mean relative gaps decline with the increase of $n$, but at different rates.  At the boundary $n=d=30$, the mean relative gaps are 30.40\% for SAA, 19.99\% for Gaussian, 22.25\% for GMM, and 18.26\% for Kernel $(h_0)$ which uses the reference bandwidth $h_0$.  Kernel $(h_0)$ has the smallest estimated mean gap at $n=30$, while the simpler Gaussian model has the smallest estimated mean gap for $60\leq n\leq2500$.  The correctly specified two-component GMM has the smallest estimated mean gap from $n=5000$ onward and reaches 0.114\% at $n=20000$, compared with 0.236\% for SAA and 0.306\% for Gaussian.

Figure \ref{fig:simulationnh}(b)--(c) examine the bandwidth effect. For visual clarity, they display the bandwidth curves for the selected sample sizes $n\in\{30,60,120,250,1250,5000,20000\}$. All ten sample sizes are used in the calculations and in Figure \ref{fig:simulationnh}(a).  On the discrete grid, the multiplier that achieves the minimal relative CVaR optimality gap is 1 at $n=30$, 1.5 at $n=60$ and 120, 1 at $n=250$ and 500, 0.5 at $n=1250$, 0.25 at $n=2500$ through 10,000, and 0 at $n=20000$.  Among the candidate values, multipliers of 1 or 1.5 yield the smallest mean
relative CVaR gap for $n=30,60,$ and $120$. After $n=120$, the grid-best
multiplier decreases from 1 to 0.5 and then to 0.25, eventually reaching zero
at $n=20000$.  Compared with SAA, the grid-best positive bandwidth reduces the mean relative CVaR optimality gap by 39.9\%, 34.4\%, and 30.0\% at $n=30$, 60, and 120, respectively. The corresponding reductions are 31.8\%, 18.3\%, 13.7\%, and 10.0\% at $n=250$, 500, 1,250, and 2,500, while the benefit is below 5\% at $n=5000$ and 10,000 and disappears at $n=20000$.  Meanwhile, the effective asset count increases monotonically with the increase of the bandwidth, but $h/h_0=4$ produces substantial risk bias.  These results are consistent with the bias--variance tradeoff of Kernel
regularization in CVaR optimization. A moderate positive bandwidth increases
diversification and can reduce the relative CVaR gap in small samples, whereas
the largest multiplier considered, $h/h_0=4$, produces a substantially larger
relative CVaR gap.

\FloatBarrier

\subsection{CVaR and Bernstein Approximation of Chance Constraint}

This experiment illustrates the relation between the feasible sets derived in Section~\ref{sec:CACCP}.  Unlike the preceding empirical and calibrated-simulation experiments, it uses a fully specified GMM with \(K=3\) to illustrate the nonconvexity of the exact chance-constrained feasible set.  We consider a portfolio of three assets, denoted Asset A, Asset B, and Hedge, whose daily loss vector follows
\[
\xi\sim\sum_{j=1}^3\pi_j\mathcal N(\mu_j,\Sigma_j),
\qquad
\pi=(0.04,0.04,0.92),
\]
with
\[
\mu_1=(0.040,0.012,-0.003)^{\rm T},\quad
\mu_2=(0.012,0.040,-0.003)^{\rm T},\quad
\mu_3=(-0.004,-0.004,-0.001)^{\rm T},
\]
and
\[
\Sigma_1=\Sigma_2=(0.0015)^2I_3,\qquad
\Sigma_3=\operatorname{diag}(0.005^2,0.005^2,0.003^2).
\]
The first two low-probability components represent asset-specific adverse regimes, while the third component represents the ordinary regime.  These parameters are stated explicitly for reproducibility and are intended as a controlled theoretical illustration.

To connect the experiment to Problem~(\ref{eq:ccp:lp}), we set
\[
X=\{x\in\mathbb R^3:x\geq0,\ \mathbf 1^{\rm T}x=1\},
\qquad
f_0(x)=-b,\qquad f(x)=x,
\]
and maximize the expected daily return, $- \E[x^{\rm T}\xi]$, on the grid $\mathcal G\subset X$ with step size 0.005 and 20,301 points.  Substituting $f_0(x)=-b$ and $f(x)=x$ into the chance constraint of
Problem~(\ref{eq:ccp:lp}) and using the definition of VaR yields
\[
\Pr\{-b+x^{\rm T}\xi\leq0\}\geq1-\alpha
\quad\Longleftrightarrow\quad
\operatorname{VaR}_{1-\alpha}(x^{\rm T}\xi)\leq b.
\]
For each grid portfolio, define
\[
\rho_{\mathrm{Exact}}(x)=\operatorname{VaR}_{1-\alpha}(x^{\rm T}\xi),
\qquad
\rho_{\mathrm{CVaR}}(x)=\operatorname{CVaR}_{1-\alpha}(x^{\rm T}\xi),
\]
and
\[
\rho_{\mathrm{Bernstein}}(x)
=\inf_{t>0}t\left[\log\E\exp\!\left\{\frac{x^{\rm T}\xi}{t}\right\}-\log\alpha\right].
\]
For method $m\in\{\mathrm{Exact},\mathrm{CVaR},\mathrm{Bernstein}\}$, a grid portfolio is feasible when $\rho_m(x)\leq b$.  We evaluate $\alpha\in\{0.025,0.05,0.10\}$ and the five common daily loss budgets
\[
b\in\{0.014,0.017,0.020,0.023,0.026\}.
\]

\begin{figure}[!htbp]
\centering
\includegraphics[width=0.78\textwidth]{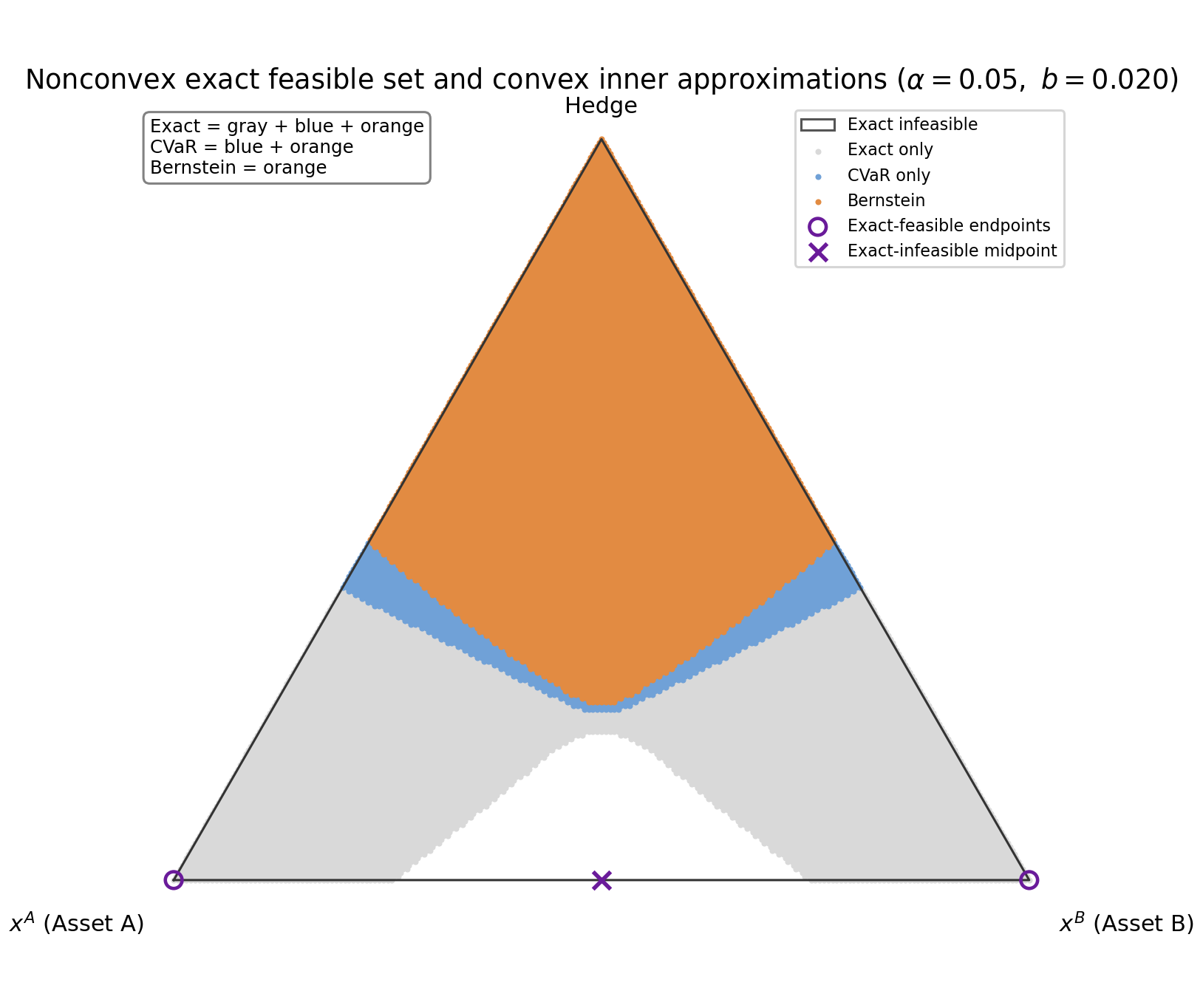}
\caption{Nonconvex Exact feasible set and its convex inner approximations for $\alpha=0.05$ and $b=0.020$. Exact consists of the gray, blue, and orange regions. CVaR consists of the blue and orange regions. Bernstein is the orange region, while the white region is Exact-infeasible. The two circled all-in-Asset-A and all-in-Asset-B portfolios, $x^A$ and $x^B$, are Exact-feasible, while the cross marks their Exact-infeasible midpoint.}
\label{fig:ccpnesting}
\end{figure}

The representative configuration $\alpha=0.05$ and $b=0.020$ gives a direct certificate that the Exact feasible set is nonconvex.  In particular, $x^A=(1,0,0)^{\rm T}$ and $x^B=(0,1,0)^{\rm T}$ are Exact-feasible, because
\[
\rho_{\mathrm{Exact}}(x^A)
=\rho_{\mathrm{Exact}}(x^B)
=0.013047<0.020,
\]
whereas their midpoint is Exact-infeasible:
\[
\rho_{\mathrm{Exact}}\!\left(\frac{x^A+x^B}{2}\right)
=0.025662>0.020.
\]
On the full grid, the Exact, CVaR, and Bernstein sets contain 18,105, 9,656, and 8,701 portfolios, respectively.  The Exact set has 2,196 infeasible grid points inside its convex hull, whereas neither convex approximation has such a convex-hull gap.  Figure~\ref{fig:ccpnesting} visualizes this geometry: the uncolored region is Exact-infeasible, the gray region is feasible only under Exact, the blue region is feasible under CVaR but not Bernstein, and the orange region is Bernstein-feasible.

Across all 15 combinations of $\alpha$ and $b$, no grid point violates
\[
\mathcal F_{\mathrm{Bernstein}}\subseteq
\mathcal F_{\mathrm{CVaR}}\subseteq
\mathcal F_{\mathrm{Exact}},
\]
and the corresponding grid-optimal returns satisfy
\[
R_{\mathrm{Exact}}\geq R_{\mathrm{CVaR}}\geq R_{\mathrm{Bernstein}}.
\]
For method $m$, let
\[
x_m^\star(\alpha,b)
\in\arg\max_{x\in\mathcal G}
\left\{-\E[x^{\rm T}\xi]:\rho_m(x)\leq b\right\}.
\]
Its optimal expected daily return, return gap relative to the Exact formulation, and exact violation probability are
\[
R_m=-\E[(x_m^\star)^{\rm T}\xi],\qquad
\Delta_m=R_{\mathrm{Exact}}-R_m,\qquad
p_m=\Pr\{(x_m^\star)^{\rm T}\xi>b\}.
\]
Table~\ref{tab:ccp} reports their averages across the five common loss budgets for each $\alpha$. For each value of $\alpha$, the CVaR approximation
has a higher average optimal return and a smaller average return gap
than the Bernstein approximation. Its average exact violation
probability is also higher, but remains below $\alpha$. Thus, the CVaR approximation is less
conservative than the Bernstein approximation in this experiment, consistent with the
feasible-set inclusion established in Section~\ref{sec:CACCP}. 
\begin{table}[!htbp]
\centering
\caption{Average optimal returns, return gaps, and exact violation probabilities under the nonconvex GMM}
\label{tab:ccp}
\setlength{\tabcolsep}{4pt}
\begin{tabular}{rrrrrrrr}
\hline
$\alpha$ &
$R_{\mathrm{Exact}}$ &
$R_{\mathrm{CVaR}}$ &
$R_{\mathrm{Bernstein}}$ &
$\Delta_{\mathrm{CVaR}}$ &
$\Delta_{\mathrm{Bernstein}}$ &
$p_{\mathrm{CVaR}}$ &
$p_{\mathrm{Bernstein}}$\\
\hline
0.025 & 0.001501 & 0.001492 & 0.001486 & 0.000009 & 0.000015 & 0.00961 & 0.00447\\
0.050 & 0.001600 & 0.001499 & 0.001495 & 0.000101 & 0.000105 & 0.02043 & 0.01282\\
0.100 & 0.001600 & 0.001548 & 0.001515 & 0.000052 & 0.000085 & 0.05617 & 0.05104\\
\hline
\end{tabular}
\end{table}

\FloatBarrier

\FloatBarrier
\section{Conclusion}\label{sec:con}

We study portfolio risk measurement and optimization when asset losses are modeled by a Gaussian mixture model.  The nice properties of GMM yield analytical expressions for moments, CVaR, and ERM and convert several stochastic portfolio models into deterministic optimization problems.  Gaussian kernel density is a special GMM and it induces explicit $l_2$-type regularization terms in the mean-variance and mean-ERM formulations, and an implicit regularization effect in the CVaR formulation through the component standard deviation $h\lVert x\rVert_2$ embedded in the Gaussian tail terms.  We also derive deterministic GMM representations of the CVaR and Bernstein approximations of chance constraints.

The Gaussian-kernel experiments show substantially lower covariance condition numbers, greater diversification, and lower turnover, together with an out-of-sample volatility pattern consistent with the bias--variance tradeoff induced by regularization.  The calibrated-GMM simulation further shows that finite-sample CVaR error declines with the increase of sample size, that the correctly specified GMM has the smallest estimated mean gap only once the sample is sufficiently large, and that, under this calibrated-GMM design, order-one Kernel bandwidth multipliers are preferred near $n=d$ while the grid-optimal multiplier generally moves toward zero beyond the smallest-sample regime.  The return-target experiment shows that tighter requirements increase tail risk and turnover and can change the ranking among the optimized methods.  Kernel is the most diversified optimized method at all three levels and has the lowest turnover under the primary and strict requirements, while Gaussian has marginally lower turnover under the loose requirement.  The stylized chance-constraint experiment exhibits a nonconvex Exact feasible set and shows how the convex CVaR and Bernstein sets provide nested inner approximations, with CVaR less conservative than Bernstein.  At the same time, the out-of-sample results do not support a universal risk-performance ranking among GMM, Kernel, Gaussian, and SAA.  The contribution of the proposed approach is therefore analytical tractability, flexible input modeling, and the regularization interpretation rather than guaranteed empirical dominance.

The empirical analysis uses a fixed universe selected from current S\&P~500 constituents and consequently contains survivorship bias.  Future work may use point-in-time constituent data, allow time-varying mixture dynamics, incorporate transaction costs directly into the optimization model, and study formal tuning rules that jointly account for distribution fit and downstream portfolio stability.

\section*{Acknowledgments}

Parts of this paper are based on material developed in Jing Li's thesis at Tongji University (Li 2020).

\section*{References}

\begin{hangref}

\item Artzner, P., F. Delbaen, J.-M. Eber, D. Heath. 1999.
Coherent measures of risk. {\it Mathematical Finance}, {\bf 9}(3)
203-228.

\item Bandi, H., D. Bertsimas, R. Mazumder. 2019. Learning a mixture
of Gaussians via mixed-integer optimization. {\it INFORMS Journal on
Optimization}, {\bf 1}(3) 221-240.

\item Bishop, C. M. 2006. {\it Pattern Recognition and Machine
Learning}. Springer.

\item Brodie, J., I. Daubechies, C. De Mol, D. Giannone, I. Loris.
2009. Sparse and stable Markowitz portfolios. {\it Proceedings of the
National Academy of Sciences}, {\bf 106}(30) 12267-12272.

\item Brooks, C., A. D. Clare, J. W. Dalle Molle, G. Persand. 2005.
A comparison of extreme value theory approaches for determining value at risk.
{\it Journal of Empirical Finance}, {\bf 12}(2) 339--352.

\item Buckley, I., D. Saunders, L. Seco. 2008. Portfolio optimization when asset returns have the Gaussian mixture distribution. {\it European Journal of Operational Research}, {\bf 185}(3) 1434-1461.

\item Cario, M. C., B. L. Nelson. 1997. Modeling and generating random vectors with arbitrary marginal distributions and correlation matrix. 1-19. Technical Report, Department of Industrial Engineering and Management Sciences, Northwestern University, Evanston, Illinois.

\item Cui, X., X. Sun, S. Zhu, R. Jiang, D. Li. 2018. Portfolio optimization with nonparametric value at risk: A block coordinate descent method. {\it INFORMS Journal on Computing}, {\bf 30}(3) 454-471.

\item Danielsson, J., C. G. de Vries. 2000. Value-at-risk and extreme
returns. {\it Annales d'\'Economie et de Statistique}, {\bf 60}
239--270.

\item Duffie, D., J. Pan. 1997. An overview of value at risk. {\it Journal of Derivatives}, {\bf 4}(3) 7-49.

\item F\"{o}llmer, H., A. Schied. 2002. Convex measures of risk and trading
constraints. {\it Finance and Stochastics}, {\bf 6}(4), 429--447.

\item F\"{o}llmer, H., A. Schied. 2004. {\it Stochastic Finance: An Introduction in Discrete Time} (2nd), Chapter 4: 152-219.  Berlin, New York: Walter de Gruyter.

\item Glasserman, P. 2004. {\it Monte Carlo Methods in Financial Engineering}. Springer, New York.

\item Grant, M., S. Boyd. 2013. CVX: Matlab software for disciplined convex programming, version 2.0 beta. \url{http://cvxr.com/cvx}.

\item Hong, L. J., G. Liu. 2009. Simulating sensitivities of conditional
value at risk. {\it Management Science}, {\bf 55}(2) 281-293.

\item Hong, L. J., Z. Hu, G. Liu. 2014. Monte Carlo methods for
value-at-risk and conditional value-at-risk: A review. {\it ACM
Transactions on Modeling and Computer Simulation}, {\bf 24}(4)
Article 22.

\item Hu, Z., W. Sun, S. Zhu. 2022. Chance constrained programs with
Gaussian mixture models. {\it IISE Transactions}, {\bf 54}(12)
1117--1130.

\item Hu, Z. 2025. Statistical properties of mean-variance portfolio
optimization. {\it Proceedings of the 2025 Winter Simulation
Conference}, 3250--3261.

\item Huisman, R., K. G. Koedijk, R. A. J. Pownall. 1998.
VaR-x: fat tails in financial risk management.
{\it Journal of Risk}, {\bf 1}(1), 47--61.

\item Li, J. 2020. {\it Risk Measurement and Optimization of Portfolios Based on Gaussian Mixture Distribution}. Master's thesis, Tongji University,
Shanghai, China (in Chinese). Available at
\url{https://d.wanfangdata.com.cn/thesis/D02565684}.

\item J. P. Morgan, 1997. CreditMetrics Technical Document, J.P. Morgan, New York.

\item Markowitz, H. 1952. Portfolio selection.
{\it The Journal of Finance}, {\bf 7}(1) 77-91.

\item McLachlan, G. J., D. Peel. 2000. {\it Finite Mixture Models}. New York: Wiley.

\item Nadarajah, S., S. Chan, E. Afuecheta. 2017. Tabulations for value
at risk and expected shortfall. {\it Communications in Statistics-Theory
and Methods}, {\bf 46}(12) 5956-5984.

\item Nemirovski, A., A. Shapiro. 2006. Convex approximations of
chance constrained programs. {\it SIAM Journal on Optimization},
{\bf 17}(4) 969--996.

\item Pender, J. 2015. The truncated normal distribution:
Applications to queues with impatient customers.
{\it Operations Research Letters}, {\bf 43}(1) 40--45.

\item Rockafellar, R. T., S. Uryasev. 2000. Optimization of conditional
value-at-risk. {\it The Journal of Risk}, {\bf 2} 21-41.

\item Rockafellar, R. T., S. Uryasev. 2002. Conditional value-at-risk
for general loss distributions. {\it Journal of Banking and
Finance}, {\bf 26} 1443-1471.

\item Tibshirani, R. 1996. Regression shrinkage and selection via
the Lasso. {\it Journal of the Royal Statistical Society: Series B
(Methodological)}, {\bf 58}(1) 267--288.

\item Venkataraman, S. 1997. Value at risk for a mixture of normal distributions: The use
of Quasi-Bayesian estimation techniques. {\it Economic Perspectives}, Federal Reserve Bank
of Chicago, {\bf 21} 2-13.

\item Wang, J., M. R. Taaffe. 2015. Multivariate mixtures of normal distributions: properties, random vector generation, fitting, and as models of market daily changes. {\it INFORMS Journal on Computing}, {\bf 27}(2) 193-203.

\item Yao, H., Z. Li, Y. Lai. 2013. Mean-CVaR portfolio selection: A nonparametric estimation framework. {\it Computers \& Operations Research}, {\bf 40}(4) 1014-1022.

\item Zangari, P. 1996. An improved methodology for measuring VaR. {\it RiskMetrics Monitor}, Reuters/JP Morgan.

\end{hangref}

\end{document}